\documentclass[
subscriptaddress,
 reprint,
superscriptaddress,
 amsmath,amssymb,
 aps,
]{revtex4-2}

\usepackage{docmute}

\usepackage{titletoc}

\contentsmargin{2.55em}
\dottedcontents{section}[3.8em]{}{2.3em}{1pc}
\dottedcontents{subsection}[6.1em]{}{3.2em}{1pc}

\usepackage{placeins}
\usepackage{soul} %
\usepackage{xcolor}

\usepackage{graphicx}%
\usepackage{dcolumn}%
\usepackage{bm}%
\usepackage{amsmath, amsthm}
\usepackage{amssymb}
\usepackage{fontspec}
\newcommand{\boxtitlefont}{\sffamily}

\usepackage{orcidlink}

\usepackage[most]{tcolorbox}

\definecolor{boxblue}{HTML}{738FC1}
\colorlet{boxframe}{boxblue!65!black}   %
\colorlet{boxtitle}{boxblue!70!black}   %
\colorlet{boxback}{boxblue!8!white}     %

\newcounter{boxeqsave}                  %
\newcounter{boxfig}                     %

\newtcolorbox[use counter=boxctr]{paperbox}[2][]{%
  enhanced,
  parbox=false,
  float*=tbp,                 %
  width=\textwidth,
  colback=boxback,
  colframe=boxframe,
  colbacktitle=boxtitle,
  coltitle=white,
  fonttitle=\boxtitlefont\bfseries,
  title={Box~\thetcbcounter: #2},
  arc=0.5mm, boxrule=0.9pt,
  left=4mm, right=4mm, top=3mm, bottom=3mm,
  toptitle=1mm, bottomtitle=1mm,
  before upper={%
    \setlength{\parindent}{1.5em}%
    \setcounter{boxeqsave}{\value{equation}}%
    \setcounter{equation}{0}%
    },
  after upper={\setcounter{equation}{\value{boxeqsave}}},
  #1
}

\newcommand{\boxcaptioncustom}[2][Figure \theboxfig]{%
  \refstepcounter{boxfig}%
  \par\smallskip
  {\small
   \leftskip=0pt \rightskip=0pt
   \parfillskip=0pt plus 1fil
   \parindent=0pt
   \textbf{#1.} #2\par}}

\begin{document}

\preprint{APS/123-QED}

\title{A differential geometry of gene regulatory networks}%

\author{Joseph A. Landsittel\,\orcidlink{0000-0001-6586-4924}}
\email{landsittel@u.northwestern.edu}
\affiliation{Department of Engineering Science and Applied Mathematics, Northwestern University, Evanston, Illinois 60208}
\affiliation{Department of Mechanical Engineering, Yale University, New Haven, Connecticut 06520}

\author{Gabriel L. Salmon\,\orcidlink{0000-0003-2163-8399}}
\altaffiliation{J.A.L. and G.L.S. contributed equally to this work.}
\affiliation{NSF-Simons National Institute for Theory and Mathematics in Biology, Chicago, IL 60611}

\author{Rob Phillips\,\orcidlink{0000-0003-3082-2809}}
\email{phillips@pboc.caltech.edu}
\affiliation{Department of Physics, California Institute of Technology, Pasadena, California 91125}
\affiliation{Division of Biology and Biological Engineering, California Institute of Technology, Pasadena, California 91125}

\author{Madhav Mani\,\orcidlink{0000-0002-5812-4167}}
\email{m.mani@imperial.ac.uk}
\affiliation{Department of Mathematics, Imperial College London, London, UK SW72AZ}
\affiliation{Department of Engineering Science and Applied Mathematics
 Northwestern University, Evanston, Illinois 60208}
 \affiliation{National Institute for Theory and Mathematics in Biology, Chicago, IL 60611}

\begin{abstract}

Two emerging narratives seek to understand the dynamics of gene regulation. One of these avoids the complexity of regulatory networks by taking a phenomenological view, painting the cellular decisions as obeying gradient descent along an abstract landscape. The second instead embraces molecular realism and applies statistical mechanics to understand key motifs in regulatory networks. However, while the former landscape models  can provide a simple representation for higher dimensional networks, the approach cannot reproduce trajectories 
from networks which are not gradient flows (i.e., show any non-conservative character, as expected of most regulation). Here, we bridge the gap between these two approaches by both studying how a landscape might be constructed from a regulatory network and quantifying the extent to which such landscapes may recapitulate molecularly explicit dynamics. The crucial feature which permits this bridge is a metric yielding the measurement of distances in gene expression space; this metric qualitatively and quantitatively changes the dynamics of differentiation and has been neglected thus far. We derive exact metric-landscape decompositions for key biological networks, and show how their myriad functionalities, timing, and noise structures are tuned by the nontrivial metrics these networks manifest. Together, these results argue that dominant metaphors for cellular behaviors should be enlarged beyond flows down landscapes, give concrete mathematical tools to do so, and attest to how biology may use these distinct features to steer regulatory dynamics.
\end{abstract}

\maketitle

\section{Introduction}

To sense their environment or differentiate their state, cells must orchestrate changes in the expression of up to hundreds of genes in precise, reproducible sequences. While imaging and sequencing based measurements provide increasing experimental resolution to the dynamics of gene expression, we lack a complete theoretical infrastructure that helps classify, predict, and understand these dynamics. There are two existing approaches which each present distinct challenges, and until now they have been incompatible with each other.

The first approach is to articulate how each gene $g_i$ in a network $\textbf{g}$ changes in time according to some dynamics $\dot{g_i} = f_i(\textbf{g}; \textbf{c})$.  This emerges naturally from the observation that there are genes whose job it is to regulate other genes, which was first discovered in the 1960s by Jacob and Monod, who established that bacteria rank order their carbon preferences \cite{monod1961teleonomic}. Much work has been done to describe such regulatory dynamics using various forms, from phenomenological `Hill type' models \cite{Alon2006SystemsBiology, hill1910effects, hill1913combinations} and polynomial approximations \cite{Vilar2003} to principled thermodynamic approaches \cite{Shea1985}. Importantly, a dependence on inducer molecule concentrations, $\textbf{c}$, (which may activate and deactivate transcription  through a process known as allostery \cite{phillips2020molecular}) may be incorporated with use of statistical mechanics; a benefit of this approach is that parameter values represent real and interpretable features of the network which may be measured in a lab.

Though widely useful in studying \textit{regulatory motifs} (or, recurrent patterns within larger networks \cite{Alon2006SystemsBiology, yang2026}), network complexity presents a challenge to its universal applicability. For one, as the number of parameters increases with network size and there are frequently many distinct  choices of parameters which produce identical dynamics \cite{sethna2007universally, sethna2008sloppiness}; in such cases, parameter values cannot be determined from model fitting. A more general problem is that networks may simply be unknown.

A second approach motivated by Conrad Waddington's cartoon of an `epigenetic landscape' \cite{waddington1957strategy} avoids this problem by taking a small number of abstract collective variables ($x_1$, $x_2$, ...) to parameterize a landscape $\varphi(\textbf{x})$ whose negative gradient determines the system dynamics, $\dot{\textbf{x}} = - \nabla \varphi(\textbf{x})$. The potential $\varphi(\textbf{x})$ can be determined from gene expression trajectories by fitting either an algebraic normal form from a library of minimal candidates \cite{thom1969topological, cislo2025reconstructing} or with machine learning \cite{Howe2024Learning}. This operation of assuming a landscape is put to wide practical use, prompting development of algorithms and analysis to interpret new experiments \cite{cislo2025reconstructing, schiebinger2019optimal,yampolskaya2026hopfield}. The role of inducer molecules $\mathbf{c}$ can be accounted for through the tilting of the landscape, for instance as $\varphi^{\mathrm{eff}}(\mathbf{x},\mathbf{c}) = \varphi + \textbf{x}^T\boldsymbol\psi(\textbf{c})$ and $\boldsymbol\psi(\textbf{c})$ modulates this tilting. This specification works in the sense that it leads to $\dot{\textbf{x}} = - \nabla \varphi - \boldsymbol\psi(\textbf{c})$, with the tilting taken as additive. In the context of differentiation, this provides an interpretation where signaling can activate and deactivate cell states by modulating a landscape, where bifurcations create and destroy minima \cite{boukacem2026}. 

\begin{figure}[t!]
    \centering
    \includegraphics[width=\linewidth]{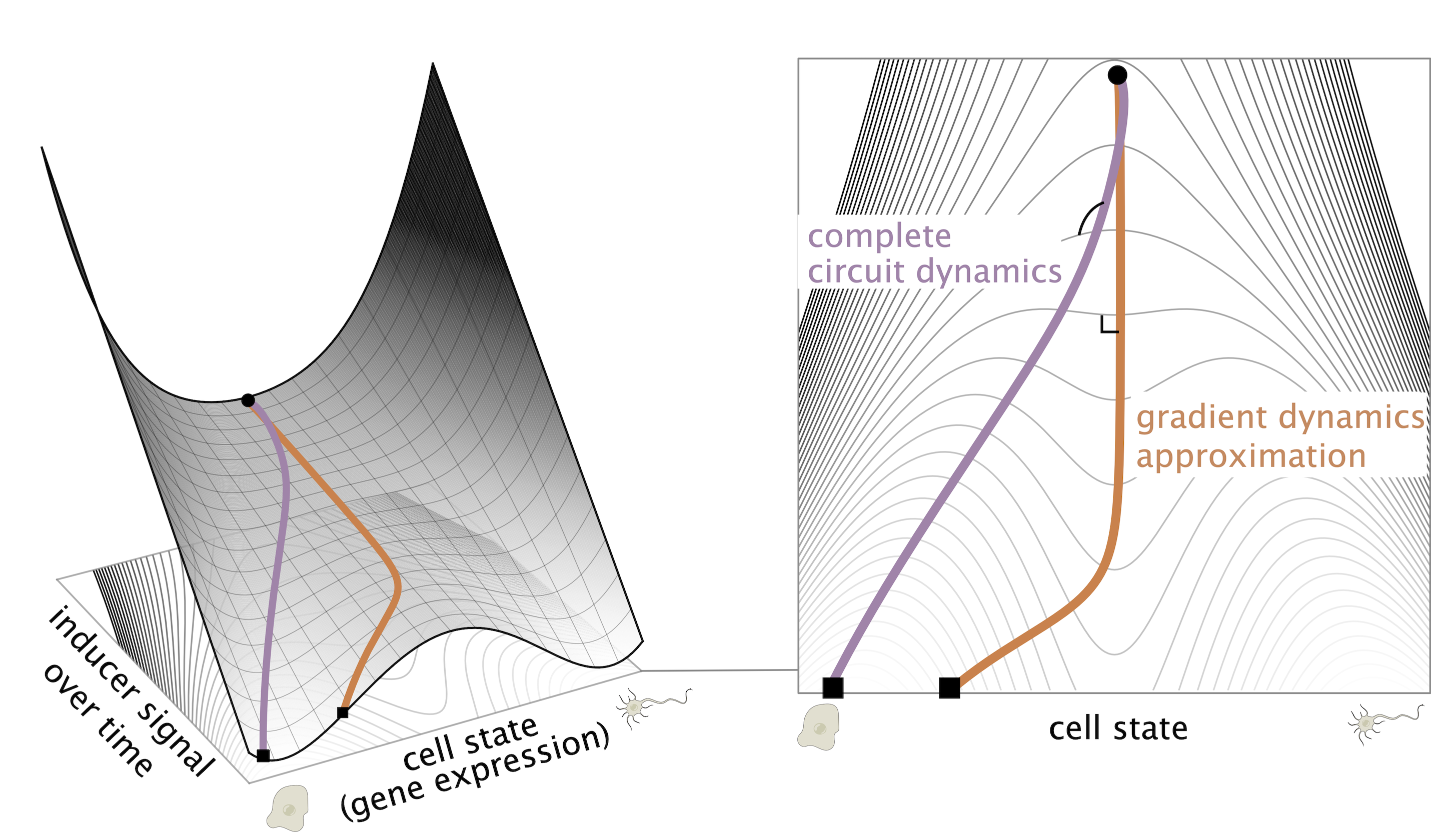}
    \caption{Dynamical systems, including those that steer cell fate or gene expression, are commonly described as rolling down some potential; shown is an example algebraic landscape given by $\varphi(g;c) = \frac{1}{4}g^4 - \frac{1}{2}cg^2 - c$, where $g$ is the gene expression state and $c$ is an inducer concentration increasing with time. These dynamics are illustrated by the strictly-downhill \textcolor[HTML]{D78B5E}{orange} trajectory. However, not all dynamics may be captured by pure gradient descent; instead a richer set of dynamics are subject to the further impacts of a metric geometry (local stretching in coordinate space), as schematized by the example \textcolor[HTML]{AB85AC}{lavender} trajectory.}
    \label{fig:1}
\end{figure}

A limitation to this approach is that the presumption of gradient dynamics greatly restricts the class of systems which can be modeled. In particular, a gradient dynamical system must be conservative, meaning it has a symmetric Jacobian matrix; that is, $\partial \dot{x_i} / \partial x_j = \partial \dot{x_j} / \partial x_i$; this is a restrictive constraint in how genetic coordinates interact with each other. Engineering approximations is of course essential when building models, but a priori this compels a broad question: to what extent do trajectories of cellular differentiation obey or violate this symmetry? In fact, as we will show, many fundamental genetic circuits \cite{Alon2006SystemsBiology, hill1910effects, hill1913combinations, yang2026} (such as Hill or thermodynamic models of mutual repression or activation) are all manifestly non-conservative, owing to asymmetries in the interactions between their constituents. Hence, they can be generically expected to take paths deviating from strict gradient descent on any landscape. Figure \ref{fig:1} illustrates this fact by displaying two trajectories; while each reduce their value along the same potential function in time, only one (shown in \textcolor[HTML]{D78B5E}{orange}) was generated from a conservative vector field, while the other (shown in \textcolor[HTML]{AB85AC}{lavender}) results from a nontrivial metric. In Box 1, we compare the mathematics of these thermodynamic and gradient descent approaches more explicitly.

This raises a question: is there a class of system which maintains the rigidity and simplicity of having a landscape like potential function drive dynamics, but does not restrict attention only to conservative vector fields? This wish is in part motivated by the reproducible, qualitatively-downhill dynamics of the developing embryo, but extends to a much wider class of regulatory dynamics. For instance, we do have a very generic capacity to perform a so-called Helmholtz decomposition to the dynamics of a vector field, where $\dot{\textbf{x}} = - \nabla \phi + \nabla \cdot A$ for some potential $\phi$ alongside an additional term driving curl in the dynamics \cite{Zhou2012}. From this one might be tempted to generally account for dynamical asymmetries (i.e. asymmetries in the Jacobian) by including this divergence free component $\nabla \cdot A$. However, the potential provided by this very general description of dynamics does not necessarily decrease along trajectories (i.e. $\phi$ is not necessarily a \textit{Lyapunov function}).

What we are looking for is the class of systems referred to as \textit{metric-gradient} (also known as \textit{gradient-like}), which have been studied by Smale and colleagues \cite{smale1961gradient, smale1967differentiable, guckenheimer1983nonlinear}; they can be written as
\begin{subequations}
\begin{align}
    \text{\color[HTML]{AB85AC}metric-gradient:}
    \hspace{8pt}
    G\dot{\mathbf{x}} = -\nabla\varphi.
    \label{eq:metric-gradient}
\end{align}
On the left hand side we introduce a symmetric, positive definite matrix $G$, called a metric, which constitutes the departure from strict gradient dynamics,
\begin{align}
    \text{ \color[HTML]{D78B5E}strict gradient:}
    \hspace{8pt}
    \dot{\mathbf{x}} = -\nabla\varphi.
    \label{eq:strict-gradient}
\end{align}
\end{subequations}
The word `metric' only means `measure,' as in, to measure distance in a coordinate system. For example, in Cartesian three-dimensional space, $I$ is the corresponding metric and the length of a vector is found as $|d\textbf{x}|^2 = dx^2 + dy^2 + dz^2$. In spherical coordinates ($r$, $\theta$, $\phi$) there is another metric where $G_{11} = 1$, $G_{22} = r^2$, and $G_{33} = r^2 \sin^2 \phi$, (and $G_{ij} = 0$ for $i\neq j$) which means that $|d\textbf{x}|_G^2 = dr^2 + r^2 d \theta^2 + r^2 \sin^2 \phi d \phi^2 $. In general for a particular coordinate system we may use its metric $G$ to measure the length $|\mathbf{x}|_G$ of any vector in these coordinates as $|\textbf{x}|_G^2 = \textbf{x}^T G \textbf{x}$. Crucially, there is a subtle difference between the metric-gradient system and the strict gradient system, where the former obeys gradient descent modulated by a metric, and the latter is conservative and hence requires only a potential function to specify dynamics.

\begin{paperbox}[label=box:arch, title={Box: Two unreconciled views on modeling gene expression}]{Two unreconciled views on modeling gene expression}

A challenge in studying gene expression is the desire to model complex architectures while maintaining molecular realism. This is generally resolved by prioritizing one objective over the other. With statistical mechanics, for instance, we may define the rate of gene expression, $\dot{g_i}$, as a function of the probability that the promoter is in the `on', transcriptionally-active, state. If production results from transcription factors binding or unbinding from a gene's promoter region, then we are invited to articulate the probability of each possible state of the promoter in terms of disassociation constants, $K$, and couplings between transcription factors, $\omega$. In Figure Box (\textit{A}) we share the resulting equations for a case where two genes repress each other and bind up to twice to either promoter. Here, $r_1$ and $r_2$ are the transcription rates, and $\delta$ is a decay rate of each gene product. 

\medskip
\noindent
\begin{minipage}[t]{0.34\linewidth}
  \vspace{0pt}
 Essential to this picture is the role of environment in tuning gene expression through the action of inducible molecules. These molecules mediate transcription by binding to transcription factors; the `effective' concentration of a transcription factor, $g^\mathrm{eff}$, is then the concentration of that factor with a bound inducible molecule. As shown by the Box Figure (\textit{A}), this binding probability, $p(c)$, depends on dissociation constants, $K_A$ and $K_I$, an energy difference between the active and inactive states, $\varepsilon$, and an effective hill coefficient, $n$. Further, we display the dynamical vector field for gene expression and see that the presence of an inducible molecule may induce or revoke bistability.
    \vspace{2pt}\\
  This molecularly-explicit approach reveals available dynamics from specified regulatory architectures; however, often for increasingly collected gene expression measurements, the underlying gene regulatory network is unknown. One solution which has been suggested is to instead focus on reproducing the emergent dynamics instead of articulating the complete underlying network. Inspired by Waddington's picture of morphogenesis proceeding downhill along a landscape \cite{waddington1957strategy}, this has been done by specifying a potential function $\varphi(\mathbf{x})$ whose minima are attractors of the regulatory network and then taking dynamics to proceed via gradient descent \cite{saez2022statistically, Howe2024Learning, cislo2025reconstructing}. 
  
\end{minipage}\hfill
\begin{minipage}[t]{0.64\linewidth}
  \vspace{0pt}
  \centering
  \includegraphics[width=\linewidth]{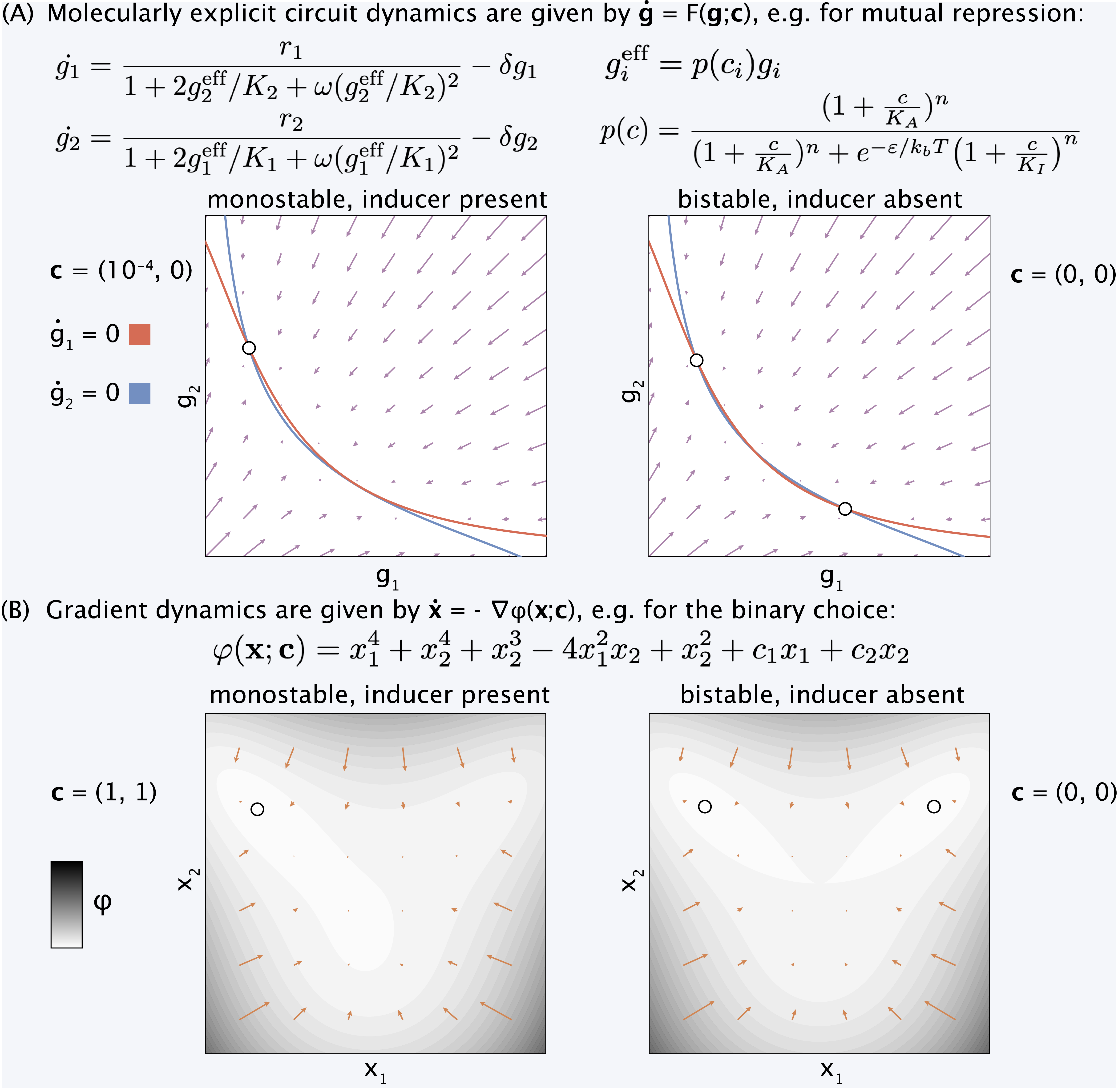}
  \boxcaptioncustom[Box Figure]{A tale of two modeling architectures. (A) Statistical mechanics may be applied to articulate molecularly explicit circuit dynamics. Shown are the equations and corresponding vector field for mutual repression; we display this for two sets of inducer molecule concentrations which demonstrate that the circuit may produce monostability or bistability. (B) Normal form algebraic landscapes may reproduce specified dynamics, where landscape minima are attractors of the regulatory network. One example normal form (the binary choice) is shown, and its vectorfield is given again for inducer molecule values responsible for monostability and bistability. }\label{fig:box}

\end{minipage}
\medskip \\The method assuming gradient descent often involves starting with a `normal form' algebraic landscape \cite{rand2021geometry, thom1969topological} which includes an explicit dependence on inducer molecules. In Figure Box1 (\textit{B}) we share one of such forms (the `binary choice'); again, we see how varied concentrations may tune the availability of attractor states. However, an important difference is that this landscape is abstract in the sense that its coordinates, $\textbf{x}$ (and for that matter, $\textbf{c}$), are not assumed to be literal concentrations but instead a dimensionless representation for the state of the system. Different methods have been suggested for representing the gene expression state, including Principal Component Analysis \cite{Howe2024Learning} or sorting measurements into `occupancy states' \cite{saez2022statistically}.\\ 
\noindent \\Throughout this present work, we will work to bridge these two divergent perspectives by using the ingredient of a metric (as in Eq.~\ref{eq:metric-gradient}).

\end{paperbox}

The rewriting of a dynamical system as $G\dot{\textbf{x}} = - \nabla \varphi$ reveals one interpretation of the metric as a transformation. That is, while $\dot{\textbf{x}}$ need not be a conservative vector field, $G\dot{\textbf{x}}$ must be, since it is equivalent to the gradient of some potential. In this way, we may view $G$ as a change of coordinates which effectively `rotates' the original vector field to a new one, removing dynamical asymmetries. In general, this metric $G$ can vary over state space $\mathbf{x}$ and environmental conditions such as concentrations $\mathbf{c}$, $G = G(\mathbf{x},\mathbf{c})$. In \textcolor{blue}{\textit{SI Appendix}, section S1} we further discuss the conditions for and consequences of a system being metric-gradient. Rand \textit{et al.} \cite{rand2021geometry} provides an argument that gene regulatory networks may be rewritten with such a metric, hence we use the terms `complete circuit dynamics' and `metric gradient system' interchangeably.

To accomplish this metric-landscape factorization, we develop a method for constructing a metric such that it removes dynamical asymmetries from its corresponding vector field. Applying this method will let us directly confront the existence of the metric, which has thus far been neglected. Armed with this tool, we confront two questions. First, how can molecularly-explicit (i.e., thermodynamic) dynamics be reconciled with effective landscape approaches? Second, what qualitative and quantitative features of biological dynamics does the metric account for?  

These questions follow a rich collection of prior work aimed at understanding gradient-like dynamics in the context of development \cite{rand2021geometry, Saez2022royal}, explicitly constructing statistical models from potential functions \cite{saez2022statistically, cislo2025reconstructing, Mochulska2025, Howe2024Learning, Fontaine2026}, and articulating the role of dissipation or curl terms as an extension to the landscape paradigm \cite{Wang2008, Wang2011, Zhou2012}. We review this prior work in \textcolor{blue}{\textit{SI Appendix}, section S2}. Particularly, our work builds on and departs from these foundations by explicitly performing a metric-landscape factorization on essential regulatory circuits.

Our study is organized as follows. We will first demonstrate how a dynamical system may be rewritten as a metric-gradient system in the context of two elementary examples. Then, we introduce thermodynamic models of mutual repression and activation and demonstrate in a general case how they also admit this exact factorization. Next we discuss the interpretation of the metric, particularly its function as a coordinate transformation. Further we explore the deterministic and stochastic contributions of the metric to dynamics, particularly its role in shaping the paths of trajectories as well as timing along those paths. To end we study a third circuit, the feed-forward loop, and dissect how timing delays present in differentiation might be obscured by gradient dynamics. Together, these findings illuminate how the rich dynamics steering cell biology extend beyond strict landscape flows.

\section{Results}

To accomplish the metric-landscape factorization of a dynamical system, we observe that multiplying the vector field $\dot{\textbf{x}} = \textbf{F}$ by a metric $G$ must result in a new field $G \textbf{F}$ possessing a symmetric Jacobian matrix. Hence, we solve for components $G_{ij}$ such that this holds and that $G$ is symmetric, positive definite.  We deploy this process to understand key examples in biological regulation.

\subsection{A linear example of metric-landscape decomposition}

We start with the linear system $\dot{\textbf{x}} = A\textbf{x}$. Let us assume $A$ has only real eigenvalues and is diagonalizable such that $A = V \Lambda V^{-1}$. Here, $V$ is the matrix of $A$'s eigenvectors, $\Lambda$ a diagonal matrix of eigenvalues. In such a case we can construct a matrix $G$ so that $GA$ is symmetric. As the left hand side no longer has dynamical asymmetries one may write it as the gradient of a potential function, $G \dot{\textbf{x}} = - \nabla \varphi$ for some $\varphi$. To show this it is sufficient to find one such $G$; indeed, the selection $G = V^{-T} V^{-1}$ necessarily results in $GA = V^{-T} \Lambda V^{-1}$, which is symmetric. To construct a potential function we must find $\varphi$ satisfying $GA \textbf{x} = - \nabla \varphi$; to do this we simply integrate each side and select $\varphi = -\textbf{x}^T GA \textbf{x}/2$, where $G$ is as previously defined. Furthers details are given in \textcolor{blue}{\textit{SI Appendix}, section S3}. The result is that any diagonalizable, linear system with real eigenvalues may be rewritten as gradient descent on a quadratic potential and with a metric constructed from the system's eigenvectors. Further, this solution is valid in any dimension.

\begin{figure}[h!]
    \centering
    \includegraphics[width=\linewidth]{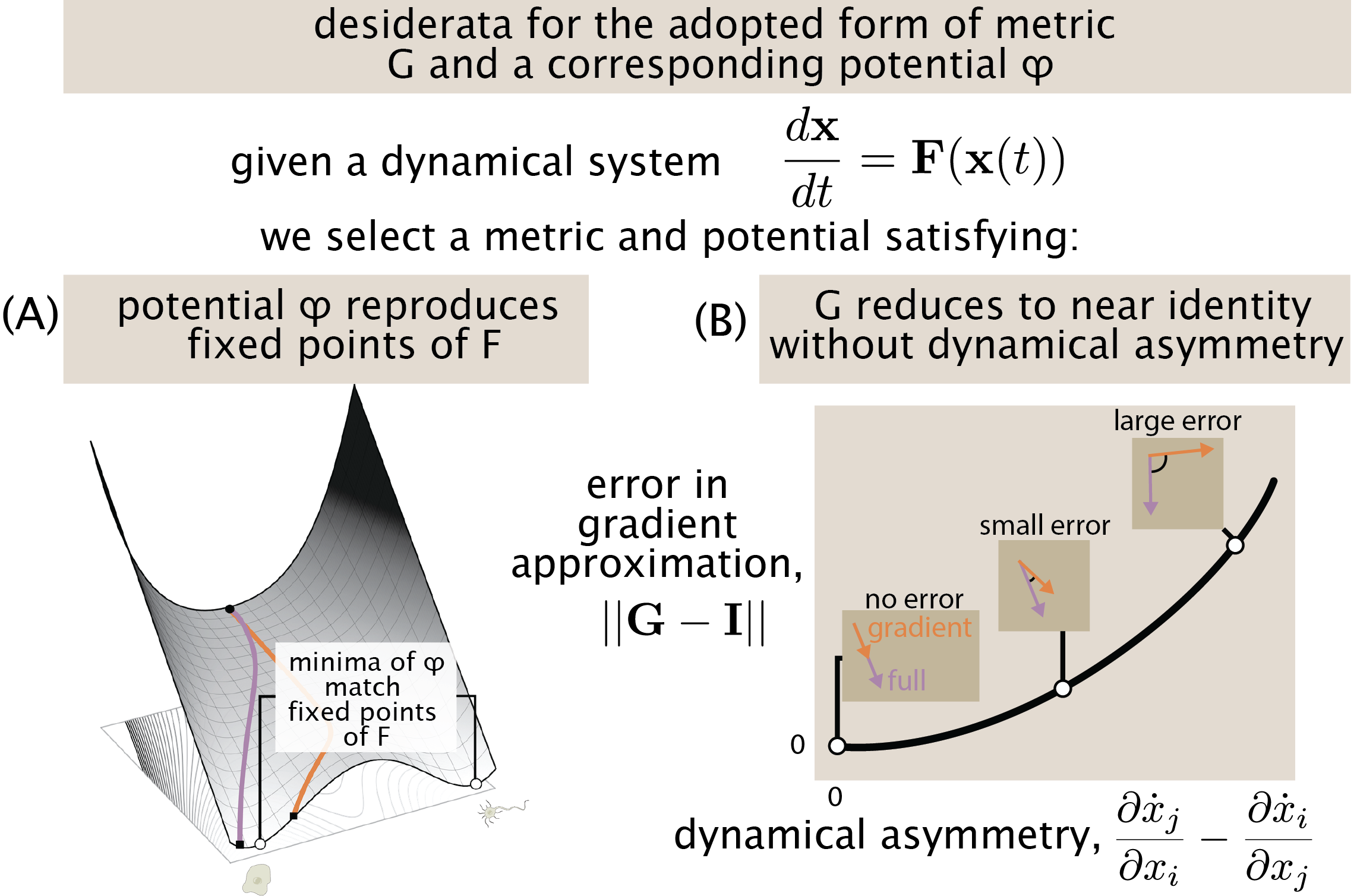}
    \caption{A metric-gradient dynamical system may be rewritten with a metric and a potential function, though this rewriting should satisfy basic requirements. (\textit{A}) The minima of the potential function should be fixed points of the original dynamical system. (\textit{B}) As dynamical asymmetries (i.e., asymmetries in the Jacobian matrix) increase, the angle between streamlines of the original system with the corresponding gradient system should increase accordingly. That is, `error' reflects the extent to which the metric-free gradient system ($G = I$) deviates from the complete circuit dynamics (i.e., metric included system).}
    \label{fig:metricDeseridata}
\end{figure}

For instance, consider the following dynamical system, 
\begin{equation}
    \dot{\textbf{x}} = - \begin{pmatrix}
    1 & 0 \\
    1 & 2 
    \end{pmatrix} \bf{x}.
\end{equation}
That the coefficient matrix is not symmetric rules out the possibility that this system is equivalent to strict gradient descent on any landscape. However, with the outlined procedure we can see that it is equivalent (i.e., $Ax = - G^{-1}\nabla\varphi$) to metric-gradient dynamics $G \dot{\textbf{x}} = - \nabla \varphi$ with the metric and Lyapunov function
\begin{align}
    G &= \begin{pmatrix}
    2 & 1 \\ 1 & 1 
    \end{pmatrix}\\
    \varphi &= \frac{3}{2}{x_1}^2 + 2x_1 x_2 + x_2^2.
\end{align}

There is an additional feature of metric-gradient systems which is well illustrated by linear dynamics: as dynamical asymmetries increase, the metric deviates from identity and hence the trajectories deviate from strict gradient descent. Further in this linear example the metric is identity when the eigenvector matrix is orthogonal (i.e., $V^TV = I$), and we can calculate an explicit formula for this deviation from orthogonality. Details are given in \textcolor{blue}{\textit{SI Appendix} section S3}; summarizing the result, if $A = S + \varepsilon N$, where $S = (A + A^T)/2$ and $\varepsilon N = (A - A^T)/2$ ($\varepsilon \ll 1$ assumed to be small), then $V^T V$ deviates from orthogonality as given by
\begin{align}
    (V^TV - I)_{ij} = 2\varepsilon \frac{v_i^TNv_j}{\lambda_j - \lambda_i}\qquad \text{ for }i\neq j\\
    (V^TV - I)_{ij} = 0\qquad \text{ for }i=j.
\end{align}
Here $\lambda_i$ and $v_i$ are the eigenvalues and eigenvectors of $S$, respectively. This increasing deviation with the magnitude of asymmetry, $\varepsilon$, demonstrates an essential property of the metric-gradient systems: that is, the corresponding gradient system which assumes $G = I$ predicts dynamics closer to the original system when dynamical asymmetries are small. The conditions which we look for when constructing a metric are displayed in Figure \ref{fig:metricDeseridata}. In the coming sections we will study this effect in the context of genetic circuits.

\begin{figure*}[t!]
    \centering
    \includegraphics[width=\linewidth]{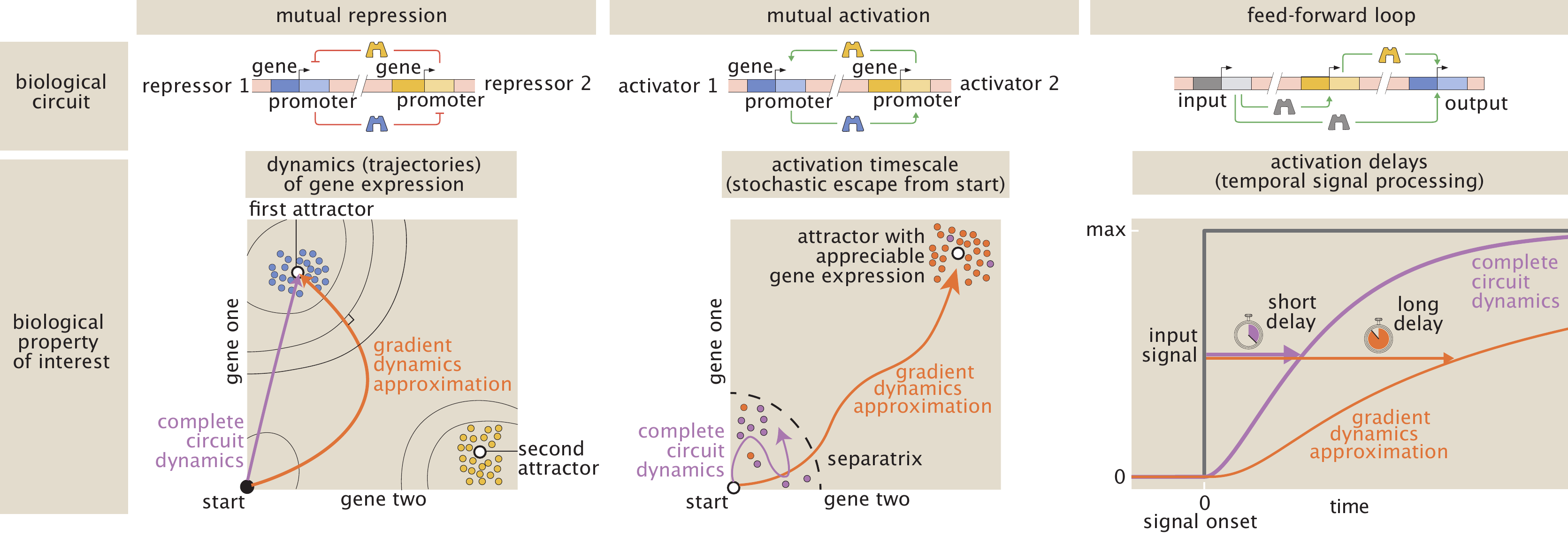}
    \caption{We study three regulatory motifs in this work, each of which is well represented in developmental dynamics and cellular differentiation; in each case we compare predictions made by a thermodynamic circuit to a metric-free (i.e., $G = I$) gradient descent equivalent. The mutual repression of two genes forces a binary decision and allows for bistability. Mutual activation creates a non-trivial attractor after the onset of a certain signal profile. The (coherent, type I) feed-forward loop tunes a delay ensuring a faithful temporal program of gene expression.}
    \label{fig:introCircuitTable}
\end{figure*}

\subsection{Hill-type regulation}

We proceed next with a simple nonlinear example having to do with gene regulatory networks, a Hill type circuit of mutual repression, given by
\begin{align}
\dot{g_1} &= - g_1 + \frac{1}{1 + g_2^2}\\
\dot{g_2} &= - g_2 + \frac{1}{1 + g_1^2}.
\end{align}
To construct a metric we wish to find $G$ such that $G \dot{\textbf{g}}$ necessarily has a symmetric Jacobian matrix, or more completely
\begin{equation}
    \partial_{g_2}\big[ G_{11}\dot{g_1} + G_{12}\dot{g_2} \big] = \partial_{g_1}\big[ G_{21}\dot{g_1} + G_{22}\dot{g_2} \big].
\end{equation}
To find a metric which satisfies this we first make a simplifying ansatz that the off diagonal entries are zero and that the remaining entries are only a function of the corresponding variable, that is, $G_{ii} = G_{ii}(g_i)$. This leads us to find that
\begin{equation}
   G_{11}  \frac{\partial}{\partial g_2} \bigg[ \frac{1}{1 + g_2^2} \bigg] = G_{22} \frac{\partial}{\partial g_1} \bigg[\frac{1}{1 + g_1^2}\bigg].
\end{equation}
From this we select
\begin{equation}
    G = \begin{pmatrix}
        \frac{2g_1}{(1+g_1^2)^2} & 0 \\
        0 & \frac{2g_2 }{(1+g_2^2)^2}
    \end{pmatrix}.
\end{equation}
We then select the potential $\varphi$ such that   $\varphi = \int G_{11} \dot{g_1} d g_1 = \int G_{22} \dot{g_2} d g_2$, or
\begin{align}
    \varphi &= \int \frac{2 g_1}{(1 + g_1^2)^2} \bigg[- g_1 + \frac{1}{1 + g_2^2} \bigg] dg_1\\
    &= \frac{1 - g_1(1 + g_2^2) - g_2(1 + g_1)^2 }{(1 + g_1^2)(1 + g_2^2)} + \arctan \bigg(\frac{g_1 + g_2}{ 1 - g_1 g_2 } \bigg).
\end{align}

These two examples show a metric landscape pair $(G,\varphi)$ is not only an abstract conceptual metaphor justifying approximations, but also may be attained explicitly and exactly, even (as here) in closed analytical form. This procedure generalizes to further nonlinearities governing biology, as we now show.

\subsection{Thermodynamic regulation}
Next, we introduce thermodynamic models for the two essential regulatory motifs which will be exploited throughout the paper: mutual repression and mutual activation. In Figure \ref{fig:introCircuitTable}(\textit{A,B}) we introduce the architecture of these motifs and the biological property they highlight. Our motivation for not applying the more standard Hill-type models \cite{hill1910effects, hill1913combinations} is that we directly account for both signaling as well as transcription factor coupling at the promoter. For each of these two circuits we account for the action of inducer molecules through a thermodynamic (Monod-Wyman-Changeux) approach; $g_i^{\mathrm{eff}} = p_i(c_i)g_i$, where
\begin{equation}
    p(c) = \frac{(1 + \frac{c}{K_A})^n}{(1 + \frac{c}{K_A})^n + e^{-\varepsilon/k_bT}\big(1 + \frac{c}{K_I}\big)^n}.
    \label{eqn:MWC}
\end{equation}
Here, $K_A$ and $K_I$ are the disassociation constants of the inducer molecule to the transcription factor in the active and inactive states, respectively; $\varepsilon$ is the energy difference between those two states, and $n$ is the number of inducers which might bind at a time. $c$ is the concentration of these inducers.

\begin{figure*}
    \centering
    \includegraphics[width=0.95\linewidth]{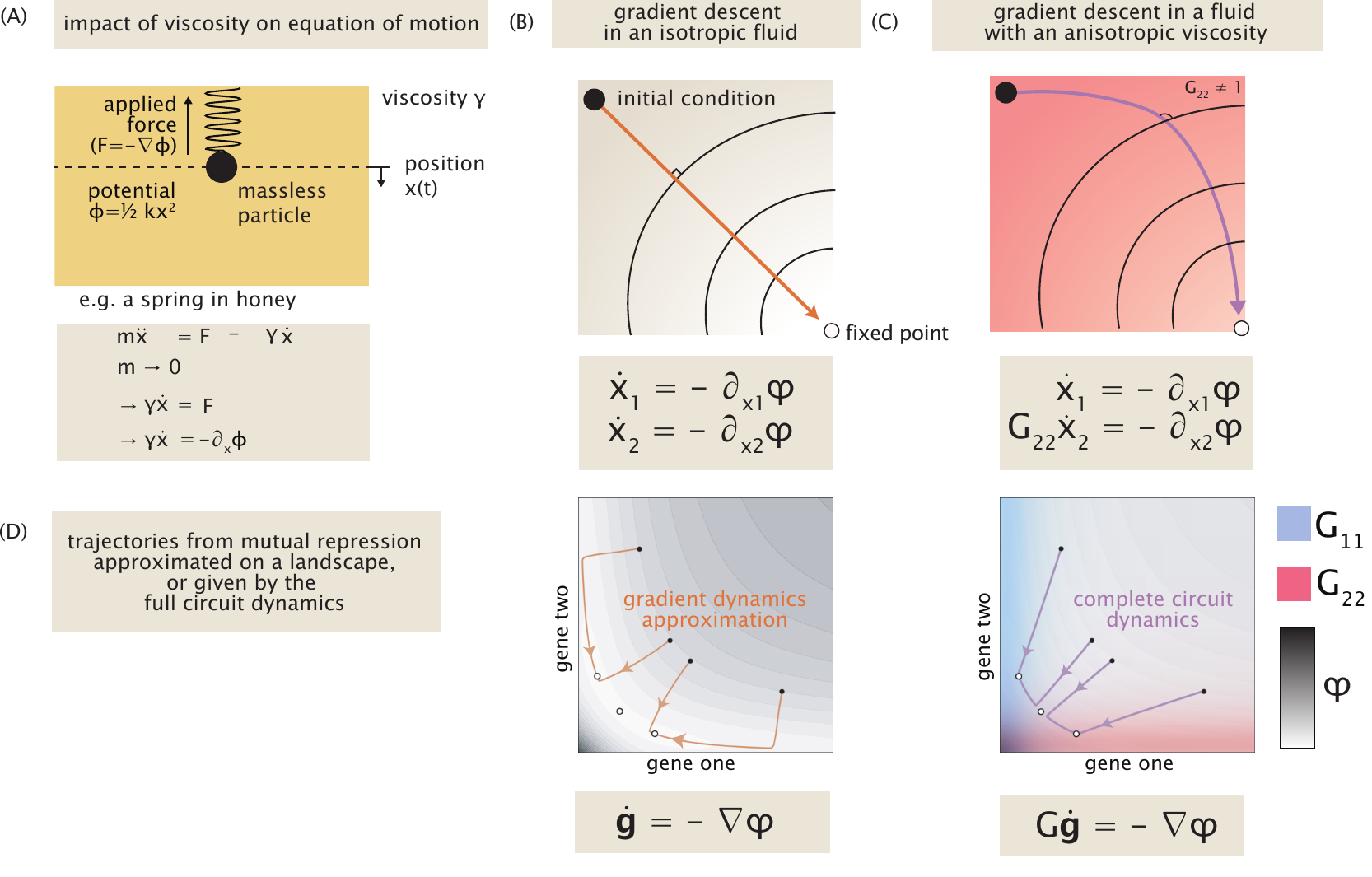}
    \caption{The influence of the metric may be interpreted as an anisotropic viscosity. (\textit{A}) A particle is shown subject to a force derivable from a potential function as well as to viscosity. If the particle's mass is negligible, then it will obey gradient descent along the potential with a speed determined by the viscosity. (\textit{B}) An equivalent path of strict gradient descent is shown for a two dimensional potential. (\textit{C}) If the viscosity is anisotropic (i.e., applicable in one dimension but not the other), then the particle will take a new trajectory which is no longer orthogonal to the contours of the potential function. (\textit{D}) The metric modulating gene expression dynamics can be thought of in this way; shown are trajectories obeying strict gradient descent along mutual repression's Lyapunov potential (\textcolor[HTML]{D78B5E}{orange}) and from the molecularly explicit dynamics (\textcolor[HTML]{AB85AC}{lavender}). Trajectories are biased in the gene one direction away from regions of high $G_{11}$ (blue) and similarly for gene two and $G_{22}$ (red).}
    \label{fig:metric_interpretation}
\end{figure*}

The mutual repression `toggle switch' shown in Figure \ref{fig:introCircuitTable}(\textit{A}) is particularly common within cellular differentiation to the extent that it can force a cell to express either one gene or the other, macroscopically contributing to a binary choice for cell state. Mathematically speaking, this circuit yields a bistable vector field and inducer signaling can translate the separatrix to expand the basin of attraction in favor of one state or the other. To make this concrete we can revisit the approach from Yang, Rousseau, Mahdavi \textit{et al.} \cite{yang2026}; consider a case where each gene product degrades at a rate $\delta$ and two of each can bind to the opposite promoter at a time. We can then appeal to Boltzmann's law to write the dynamics as a function of disassociation constants ($K$), interaction strengths ($r$), and a coupling strength $\omega$. The average rate of transcription is given by $\bar{r} = \sum_k p^kr_k$ ($p^k$ and $r_k$ the probability and corresponding rate for state $k$), and if we assume transcription occurs only when the promoter is unoccupied, the dynamics become,
\begin{align}
    \dot{g_1} &= \frac{r_1}{1 + 2g_2^{\mathrm{eff}}/K_2 + \omega(g_2^{\mathrm{eff}}/K_2)^2} - \delta g_1 \label{eqn:rep1}\\
    \dot{g_2} &= \frac{r_2}{1 + 2g_1^{\mathrm{eff}}/K_1 + \omega(g_1^{\mathrm{eff}}/K_1)^2} - \delta g_2.
    \label{eqn:rep}
\end{align}

The second motif under consideration, mutual activation, has qualitative differences in that the two attractors now represent the cases where both genes are off or both genes are on. While the off state is always stable, the stability of the on state requires a minimum threshold concentration of inducer molecules. We will recycle the model from equations (15-16) except in this case enforcing an AND gate where two transcription factors must be bound before transcription activates. The corresponding equations are given as 
\begin{align}
    \dot{g_1} &= \frac{r_1\omega(g_2^{\mathrm{eff}}/K_2)^2}{1 + 2g_2^{\mathrm{eff}}/K_2 + \omega(g_2^{\mathrm{eff}}/K_2)^2} - \delta g_1 \label{eqn:act1}\\
    \dot{g_2} &= \frac{r_2\omega(g_1^{\mathrm{eff}}/K_1)^2}{1 + 2g_1^{\mathrm{eff}}/K_1 + \omega(g_1^{\mathrm{eff}}/K_j)^2} - \delta g_2.
    \label{eqn:act}
\end{align}

Though these vector fields for two node regulatory circuits are not conservative systems (which would allow them to be written only in terms of a potential function), the mathematical theory of Morse-Smale dynamical systems \cite{smale1961gradient, smale1967differentiable, rand2021geometry} provides that they are \textit{metric-gradient}, meaning that they can be expressed as the joint action of a metric and a potential function. This leads us to our next question: is there a general means of recasting these two node circuits with a metric and a potential? The answer follows the approach we discussed for the Hill type mutual repression circuit closely.

To construct $G$ we recognize it must rotate $\dot{\textbf{g}}$ into a conservative vector field, meaning that the Jacobian of $G\dot{\textbf{g}}$ must be symmetric, or 
\begin{equation}
    \partial_{g_j}\bigg[\sum_k G_{ik}\dot{g_k} \bigg]  = \partial_{g_i}\bigg[\sum_k G_{jk}\dot{g_k}  \bigg].
\end{equation}
Though it is non unique, there is a very natural solution in two dimensions which is found by taking the ansatz $G_{ii} = G_{ii}(g_i)$ and letting $G_{ij} = 0$; making these substitutions quickly yields $G_{ii} = -\partial\dot{g_j}/\partial g_i$. 
\begin{equation}
    G = -\begin{pmatrix}
        \partial\dot{g_2}/\partial g_1 &0\\
        0 & \partial\dot{g_1}/\partial g_2
    \end{pmatrix}
    \label{eqn:metric}
\end{equation}

We say that this is natural in the sense that $G$ is proportional to identity in the limit where dynamics are conservative. To apply this metric and find the corresponding potential function one must integrate the two equations $G_{ii}\dot{g_i} = - \partial_{g_i}\varphi$ emerging from the statement $G \dot{\textbf{g}} = - \nabla \varphi$ and find the consistent solution; if one assumes both proteins to decay at the same rate, $\delta$, then the solution is
\begin{equation}
    \varphi =   \dot{g_1}\dot{g_2} + \delta \int \dot{g_2} dg_1 + \delta \int \dot{g_1} dg_2 + \delta^2 g_1 g_2.
    \label{eqn:potential}
\end{equation}
Any constant multiple can be be moved between the potential and the metric, as $k G^{-1} \nabla (\varphi/k) = G^{-1} \nabla \varphi$. Wisely placing the negation on either (\ref{eqn:metric}) or (\ref{eqn:potential}) ensures that $\varphi$ decreases with trajectories and that $G$ is positive definite.

Our third circuit, the feed forward loop, will require a new metric and potential function (derived in \textcolor{blue}{\textit{SI Appendix} section S3}), for reasons which will be made apparent.

\subsection{Mutual repression and the metric as a viscosity}

As a first step in studying this solution we ask a simple question: what is the physical interpretation of the metric? From the statement that $G \dot{\textbf{g}} = - \nabla \varphi$ we see that the units of $G$ are energy $\times$ time divided by distance in gene expression space squared, which make it equivalent to a damping coefficient or viscosity. That $G = G(\textbf{g})$ is a function of position in gene expression space then suggests there is an energy cost that depends on the path of a trajectory. In the following section we will explain how trajectories are constructed both instantaneously and globally to minimize this cost.

The impact on the paths of trajectories is most clear for a diagonal metric, $G = \mathrm{diag}(G_{11}, G_{22})$ such as the one  at equation (20) we derived from mutual repression and activation. In this case the dynamics $G \dot{\textbf{g}} = - \nabla \varphi$ reduce to
\begin{equation}
    \begin{pmatrix}
        \dot{g_1}\\
        \dot{g_2}
    \end{pmatrix} = 
    \begin{pmatrix}
        -\partial_{g_1}\varphi/G_{11}\\
        -\partial_{g_2}\varphi/G_{22}
    \end{pmatrix}.
\end{equation}
We see that the paths of trajectories are determined in part by the relative magnitude of the metric components $G_{11}$ and $G_{22}$, where for instance in regions where $G_{11} \gg G_{22}$, trajectories will `steepen' to essentially become vertical. 

We visualize this effect in Figure 4. In Figure 4(\textit{A}) we show a simple example for how this coefficient on velocity terms is equivalent to a viscosity. For two dimensions we show in Figure 4(\textit{B}) and (\textit{C}) how an anisotropy between metric components can warp the paths of trajectories. In Figure 4(\textit{D}) we repeat this but displaying the metric components and potential field for mutual repression which were given in equations (\ref{eqn:metric}-\ref{eqn:potential}). Here we see that the paths of trajectories most clearly deviate from strict gradient descent on the potential function in regions where $G_{11} \neq G_{22}$. In fact, this effect appears as a local bending to prevent trajectories from entering regions of high viscosity. 

\begin{figure}
    \centering
    \includegraphics[width=0.99\linewidth]{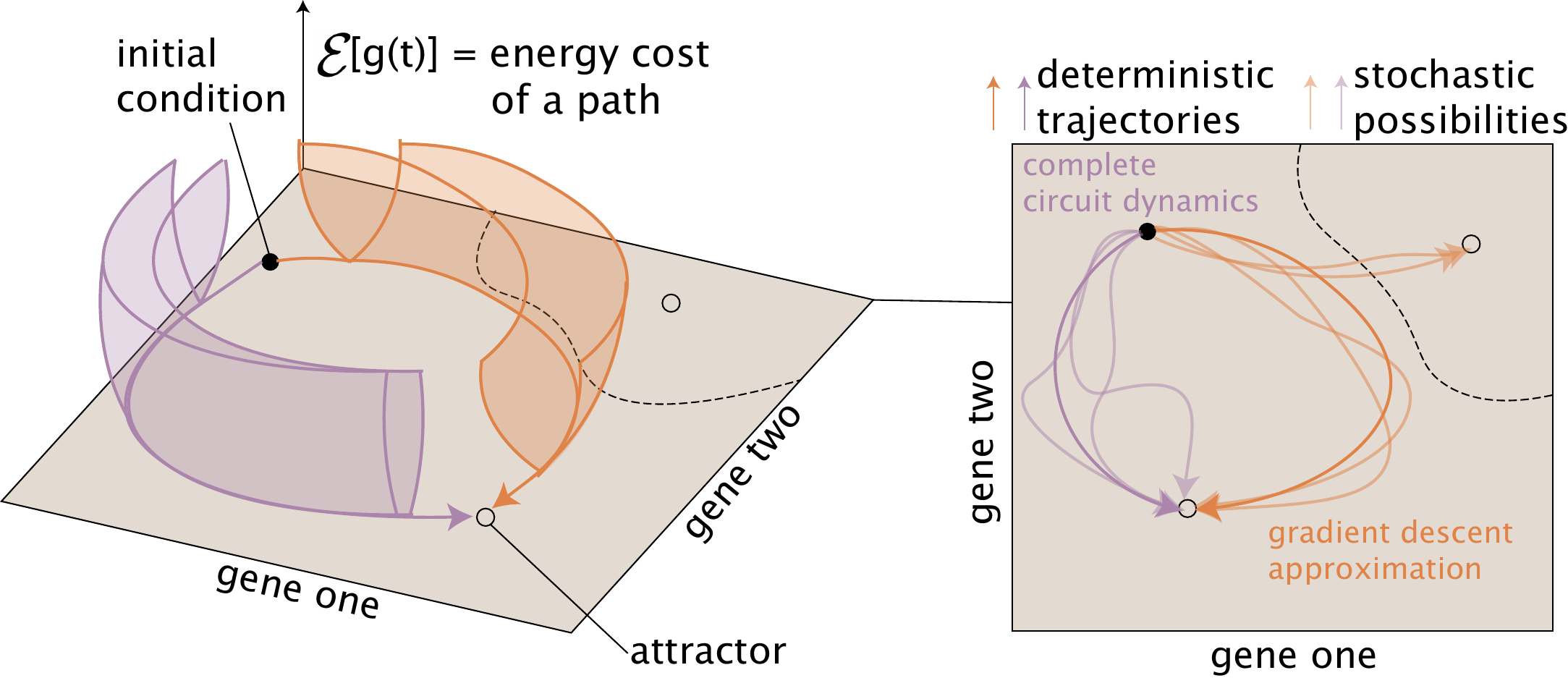}
    \caption{An energy functional quantifies the likelihood of a stochastic trajectory. (LEFT) We display two distinct paths given by the complete circuit dynamics and gradient descent; the gradient descent path passes near the separatrix separating two basins of attraction. Deterministically, each of the two models will reach the same attractor if they are initialized at the same point. (RIGHT) In the plane of gene expression coordinates, we display stochastic trajectories clustering near their deterministic equivalent. Because these trajectories take a path near the separatrix, they have a non-negligible probability of crossing into an alternative basin of attraction. }
    \label{fig:stochasticEnergy}
\end{figure}

The appearance of trajectories avoiding highly viscous regions of gene expression space as seen in Figure 4 (\textit{D}) (where the \textcolor[HTML]{AB85AC}{lavender} lines given by the complete circuit are bent away from regions of high $G_{11}$ and $G_{22}$ relative to the strict gradient system depicted in \textcolor[HTML]{D78B5E}{orange}) suggests there may be an optimization principle where paths minimize an energy cost functional. In fact, this is true for a cost given by
\begin{equation}
    \mathcal{E}[\textbf{g}(t)]  = \int |\nabla \varphi(\textbf{g})|_{G^{-1}} d\textbf{s}.
\end{equation}
Here, $d\textbf{s} = |d\textbf{g}|_G = \sqrt{\dot{\textbf{g}}^T G \dot{\textbf{g}}} dt$ and $|\nabla \varphi|_{G^{-1}} = \sqrt{\nabla \varphi^T G^{-1} \nabla \varphi}$. In \textcolor{blue}{\textit{SI Appendix} section S3} we prove that this energy achieves its minimum for the path given by the thermodynamic circuit $G \dot{\textbf{g}} = - \nabla \varphi$. Further we show that this minimum is exactly the amount the potential $\varphi$ decreases along the trajectory. That the energy loss is equal to the change in the value of the potential motivates our framing in Figure \ref{fig:metric_interpretation}(\textit{A}) of this being an overdamped system (i.e., one without inertia). The result that energy loss is minimized explains why trajectories in Figure \ref{fig:metric_interpretation}(\textit{D}) appear to avoid regions of elevated $G_{11}$ or $G_{22}$.

The re-framing of trajectories as minimizing an energy functional not only offers an intuitive justification for why trajectories avoid `viscous' regions of gene expression space, but it also provides an explicit means of estimating the likelihood that any particular trajectory is realized. In \textcolor{blue}{\textit{SI Appendix} section S3} we show that when small noise ($\epsilon \ll 1$) scales a diffusion tensor, $D = \epsilon G^{-1}$, the probability that a particular path $\textbf{g}(t)$ is realized is given by
\begin{equation}
    \frac{\mathcal{P}(\textbf{g}(t))}{\mathcal{P}^G} = \exp \bigg[ -\frac{1}{2\epsilon}\big( \mathcal{E}[\textbf{g}(t)] - \Delta \varphi \big)  \bigg].
\end{equation}
Here, $\mathcal{P}^G$ is the probability of the deterministic path emerging from the complete circuit dynamics $G \dot{\textbf{g}} = - \nabla \varphi$ and $\Delta \varphi$ is the amount that the potential decreases along the path. As was mentioned, the circuit dynamics minimize the functional so that $\mathcal{E} = \Delta \varphi$, and otherwise $\mathcal{E} \geq \Delta \varphi$,  hence any other path will be less likely. That $G$ is analogized to be a be a viscosity tensor suggests that $G^{-1}$ is a suitable choice to set diffusion statistics. The resulting equation (24) demonstrates that stochastic trajectories emerge from what is essentially a Boltzmann distribution. 

In Figure \ref{fig:stochasticEnergy} we display sample trajectories which reflect probabilities given by the energy functional in equation (23). Even though in a deterministic setting the gradient descent approximation will reach the same attractor as the complete circuit dynamics, stochastically there is a probability this falters. Another way of saying this is that there is a rate of phenotype switching between basins of attraction, and that rate is informed by both the potential function itself as well as the metric. In section G we will revisit the problem of non-zero temperature using simulations of phenotype switching for the mutual activation motif.
\begin{figure}
    \centering
    \includegraphics[width=0.99\linewidth]{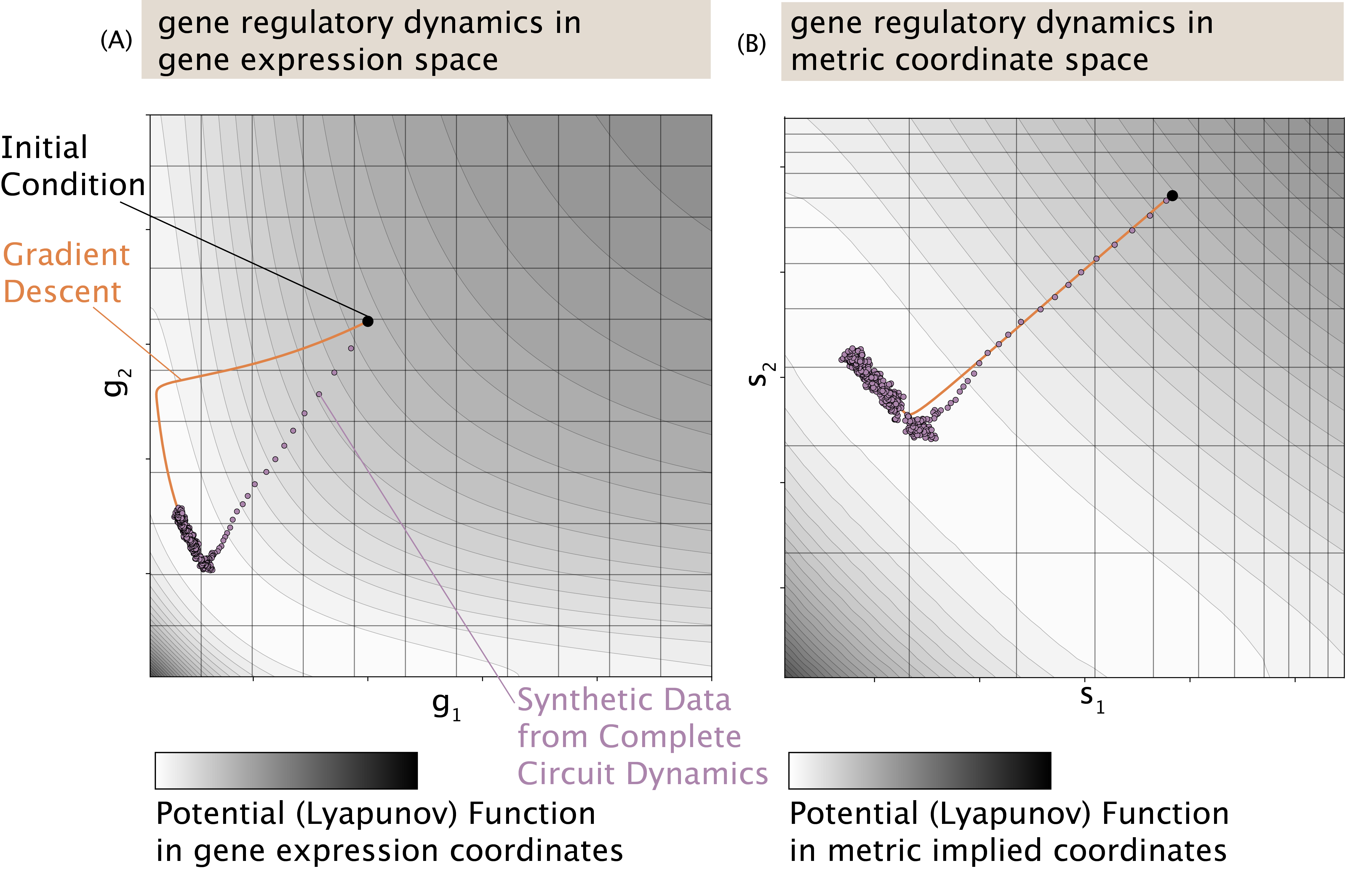}
    \caption{The metric may be interpreted as a coordinate transformation. (\textit{A}) \textcolor[HTML]{AB85AC}{Lavender} dots depict a synthetic trajectory from mutual repression generated from equations (\ref{eqn:rep1}-\ref{eqn:rep}) with small noise, and the \textcolor[HTML]{D78B5E}{orange} path depicts strict gradient descent along the Lyapunov function for that circuit. The Lyapunov function is shown in gray. (\textit{B}) The Lyapunov function and synthetic trajectory are repeated, but shown in a new coordinate system implied by the metric. The coordinate transformation is depicted by the movement of grid lines, and the path of strict gradient descent is computed according to these new coordinates.}
    \label{fig:metric_coordinates}
\end{figure}

\subsection{Mutual repression and the metric as a coordinate transformation}

In the language of differential geometry, the paths provided by the explicit circuit are `geodesics' which minimize distance in a new coordinate system; the units of this new coordinate system measure the energy cost of a displacement. Even though only a small fraction of dynamical systems are conservative, a much larger class obey gradient descent in a `warped' coordinate space. Our metric provides one such coordinate transformation which measure distances according to
\begin{align}
    d\textbf{s}^2 &= G_{11}dg_1^2 + G_{22}dg_2^2.
\end{align}
For any position in gene expression space $\textbf{g}$ there is a position in these new coordinates $\textbf{s}(\textbf{g})$ which tells one how far they have traveled according to the metric's weighting of distance. Letting $s_i$ measure this for change in expression of $g_i$, we may write $ds_i^2 = G_{ii} dg_i^2$, or
\begin{equation}
    s_i = \int_0^{g_i} \sqrt{G_{ii}(\tau)}d\tau.
\end{equation}
The important role of these new coordinates is that they can convert models of gene expression to ones of strict gradient descent in their new space. In this way, the following two equations describe the same system
\begin{align}
    G \dot{\textbf{g}} &= - \nabla \varphi\\
    \iff \dot{\textbf{s}} & = - \nabla_s \varphi
\end{align}
This framing motivates the search for a landscape in an alternative coordinate space as opposed to the original gene expression space. Said differently, while limiting attention to conservative systems appears to be a restrictive condition, in some cases the non-conservative nature of the system is only a pathology of working with the `wrong' coordinates. 

In Figure \ref{fig:metric_coordinates} we demonstrate this role of the coordinate system. In Figure \ref{fig:metric_coordinates}(\textit{A}) we display synthetic data from the molecularly explicit dynamics and show that it deviates from strict gradient descent on a corresponding Lyapunov function. In Figure \ref{fig:metric_coordinates}(\textit{B}) we demonstrate how the coordinate transformation given by equation (26) `moves' these trajectories onto a path of gradient descent. In \textcolor{blue}{\textit{SI Appendix} section S4}, we probe this problem in the context of flow cytometry (experimental trajectories) for a mutual repression circuit and conclude that a gradient descent model performs comparatively worse relative to complete circuit dynamics to predict the paths of unseen gene expression trajectories. In this exercise a landscape-like gradient descent model and thermodynamic circuit (containing curl) were both trained with two fit parameters and applied to test measurements.

\subsection{The role of inducer molecules}

Alongside the interpretation of the metric, we also ask what the role of inducer (or signaling) molecules is to regulate both it and the potential. This is the essential piece through which either the environment or nearby cells are able to regulate the gene regulatory network. The role of this signaling is at first order to alter the stability of attractor states, in this section we ask the extent to which it also shapes the component of dynamics described by the metric.

\begin{figure}[t!]
    \centering
    \includegraphics[width=0.99\linewidth]{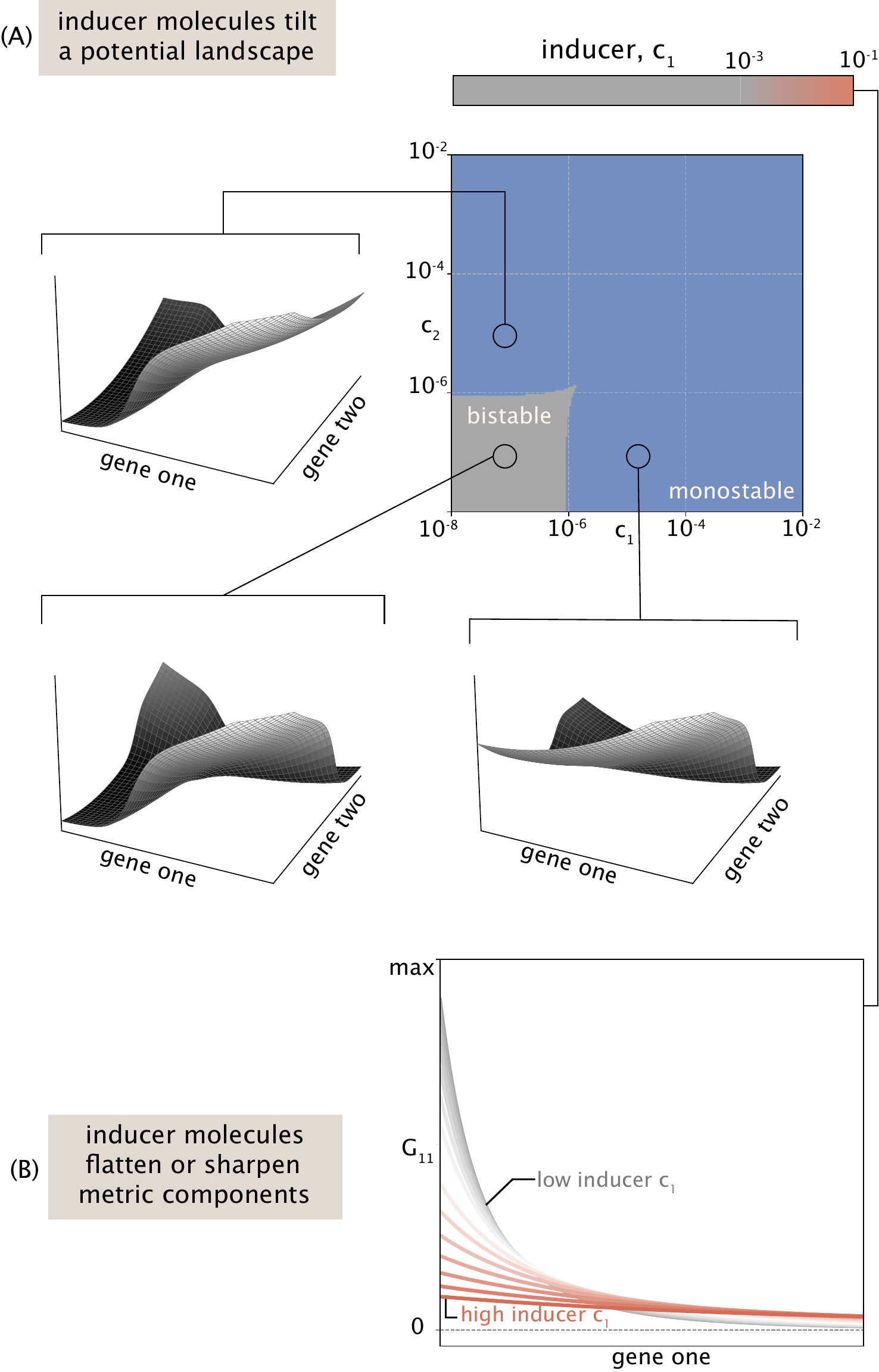}
    \caption{Inducer molecules --which reflect the states of nearby cells as well as environmental conditions-- act upon gene expression dynamics by shaping a landscape and a metric. For the mutual repression motif we display both the potential function and the metric components as a function of inducer concentration. (\textit{A}) The potential function corresponding to mutual repression tilts in response to a changing profile of inducer molecules; this tilting creates and destroys attractors (minima). (\textit{B}) Each metric component in mutual repression is a function of the corresponding gene, and that function can be `flattened' as inducer concentrations increases.}
    \label{fig:3}
\end{figure}

Again for this we will exploit the thermodynamic model for mutual repression equations (\ref{eqn:rep1}-\ref{eqn:rep}); in Figure \ref{fig:3} we visualize both the corresponding landscape equation (\ref{eqn:potential}) and metric $G_{ii} = \partial\dot{g_j} /\partial g_i$ across different portions of gene expression space and for different inducer concentrations. The result in Figure \ref{fig:3}(\textit{A}) reproduces the well established interpretation of the epigenetic  landscape tilting in response to a change in signal profile, which may both eliminate and create new basins of attraction. In Figure \ref{fig:3}(\textit{B})  however, we see that signaling not only impacts statics (the locations of fixed points), but it also necessarily impacts dynamics (the paths to reach those points). It accomplishes this by regulating the metric; in mutual repression, we can say exactly that the viscosity profile becomes isotropic in the limit of high inducer concentration. In that case the dynamics better approximate the strict gradient approximation (as $G = kI$ for some $k$, meaning that the streamlines will align with the direction of strict gradient descent). Said differently, in the limit of high signaling the metric is isotropic ($G_{11} \approx G_{22}$ across gene expression values), and this implies that the paths of trajectories will be equivalent to strict gradient descent as terms in the Jacobian matrix of equations (\ref{eqn:rep1}-\ref{eqn:rep}) becoming symmetric. Hence, the extent to which streamlines align with gradient descent along a potential function will vary as a function of the concentration of inducible molecules.

From this we see that the combined metric-landscape rewriting of the thermodynamic system naturally reveals how the action of inducer molecules tilt a potential landscape (i.e. Lyapunov function) and further that this tilting is not a complete description of their action. In addition to tilting, tuning of the metric effectively stretches and shrinks distances in gene expression, resulting in trajectories taking altered paths toward their respective minima. These results both affirm how the notion of a tilting landscape emerges from gene regulatory geometry, while also providing a description for where this notion might be incomplete.

\subsection{Stochastic escape in mutual activation}

\begin{figure}[b!]
    \centering
    \includegraphics[width=1\linewidth]{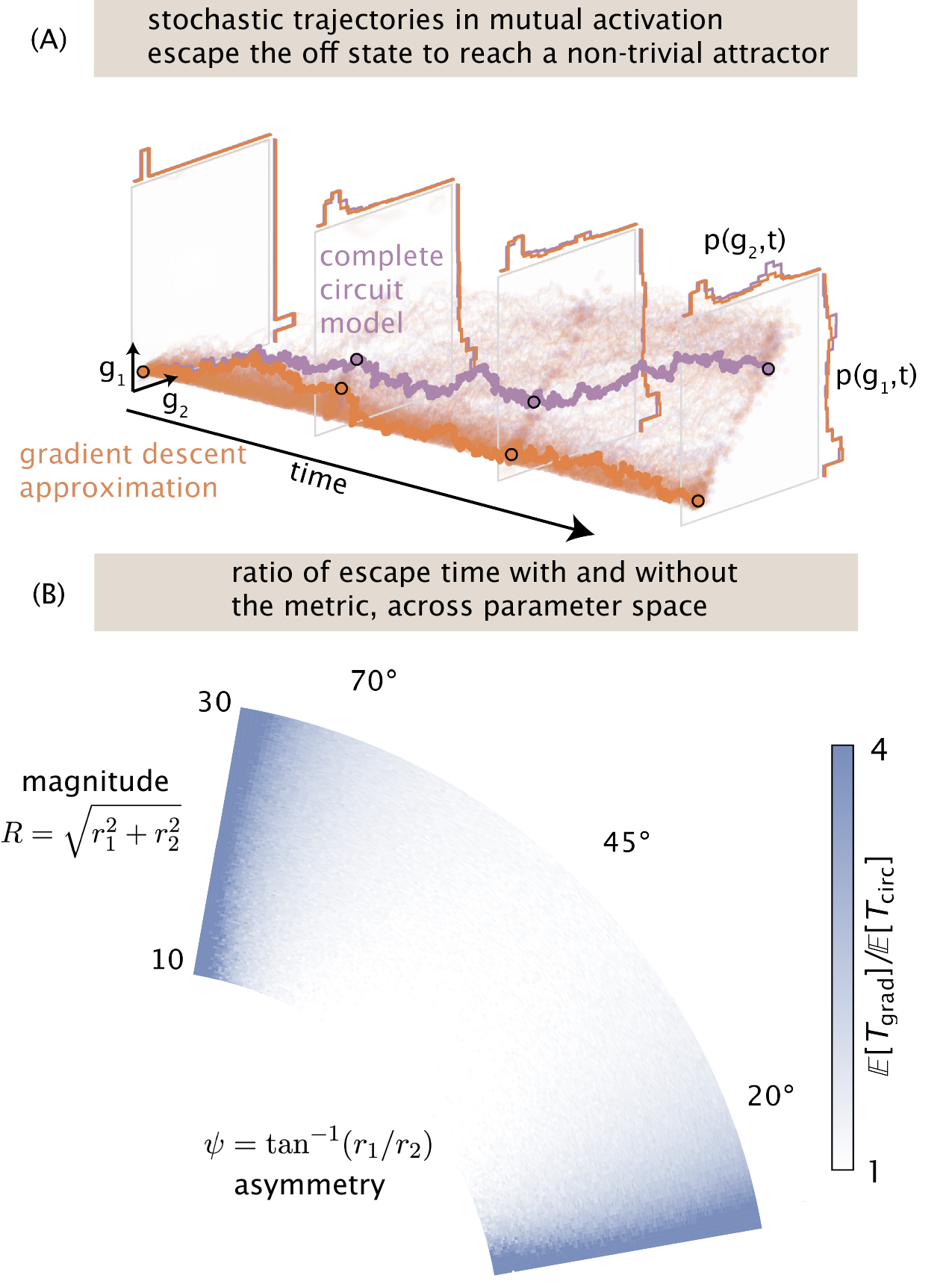}
    \caption{Stochastic trajectories escape basins of attraction at a rate which is controlled by the metric. (\text{A}) We display trajectories simulated according to the mutual activation motif equations (\ref{eqn:act1}-\ref{eqn:act}) substituted into the vector field \textbf{F} in equation (29) and initiated at the origin. Trajectories in \textcolor[HTML]{AB85AC}{lavender} are simulated from the complete circuit, those in \textcolor[HTML]{D78B5E}{orange} fix $G = I$. (\text{B}) We report the fold difference in the expected time it takes for a trajectory to `escape' the origin; darker blue reflects a faster relative time for the true circuit trajectories to escape compared to that modeled by gradient dynamics. }  %
    \label{fig:stochastic}
\end{figure} 

Having established a method for reconstructing dynamics in terms of a gradient descent with a  metric, we now move to the role of noise in interacting with timing in regulatory networks. For this problem we will apply the mutual activation circuit given by equations (\ref{eqn:act1}-\ref{eqn:act}), reserving a deterministic study of this motif for \textcolor{blue}{\textit{SI Appendix}, section S5}. As briefly mentioned before, the lack of basal transcription ensures the presence of a stable attractor at the origin. As signals accumulates, a saddle node bifurcation can occur which unlocks a nontrivial fixed point; however, as the stability of the origin did not change, the only way to access that fixed point is through a stochastic escape.

In Figure \ref{fig:stochastic}(\textit{A}) we display sample trajectories initiated at the origin and evolving according to 
\begin{equation}
    d\textbf{g} = \textbf{F}(\textbf{g}) dt + \bm{\epsilon} \sqrt{dt}
\end{equation} ($\epsilon$ is an isotropic noise magnitude). The drift $\textbf{F}$ is specified by equations (\ref{eqn:act1}-\ref{eqn:act}). Our aim in formulating this is to study the dynamics of escape from a basin of attraction and to particularly assess the role of the metric in modulating the underlying dynamics. To say a few more words first, we understand that the ridges in the Lyapunov potential $\varphi$ establish the position of the separatrix separating any attractors; that is, any path which crosses a ridge would require first increasing the value of $\varphi$ and hence is inaccessible to deterministic trajectories. However, though this establishes that the size of a basin is set by the potential, it remains unclear whether stochastic trajectories would leave those basins at another rate if strict gradient descent was enforced. That is, can a metric modulate the `effective size' of a basin of attraction?

To this end we apply our sample trajectories to compute the expected time it takes to escape to the nontrivial attractor when under the influence of  $G\dot{\textbf{g}} = -\nabla \varphi$ for either $G = G$ or $G = I$ (the latter being our strict gradient descent approximation). Assuming a Poisson process we can compute the expected time to leave the origin as $\mathbb{E}[T_{\mathrm{escape}}] = - T_{\mathrm{sim}}/\ln(1 - \phi)$, where $T_{\mathrm{sim}}$ is the simulated time and $\phi$ is the fraction of trajectories escaped. In Figure \ref{fig:stochastic}(\textit{B}) we find a stark divergence in the escape time for trajectories between the two models, indicating that the metric can effectively make the `off' state more or less attractive; moreover, the direction depends on the asymmetry of transcription factors. The interpretation is that more asymmetric regulation strengths will lead to there being more curl in the dynamics given by equations (\ref{eqn:act1}-\ref{eqn:act}); hence, the prediction  from strict gradient descent diverges from the complete circuit model. Any divergence between the two models due to changes in the magnitude of regulation (labeled $R$) does not clearly lead to a different escape rate, which is expected since it also does not lead to more or less curl in the vector field of equations (17 -18).

These results suggest approximating a non-conservative system as to obey strict gradient descent may lead to qualitatively incorrect predictions of noise statistics. Specifically, we see the metric excluded dynamics take comparatively long to reach the non-trivial attractor relative to the complete circuit dynamics. We conclude that the inclusion of the metric as an additional feature can result in a higher or lower activation barrier for trajectories to escape a basin of attraction. In relation to the action of inducible molecules, they may be able to act by tuning this barrier independent of tilting the landscape.

\subsection{Timing of the feedforward loop}

\begin{figure}
    \centering
    \includegraphics[width=0.99\linewidth]{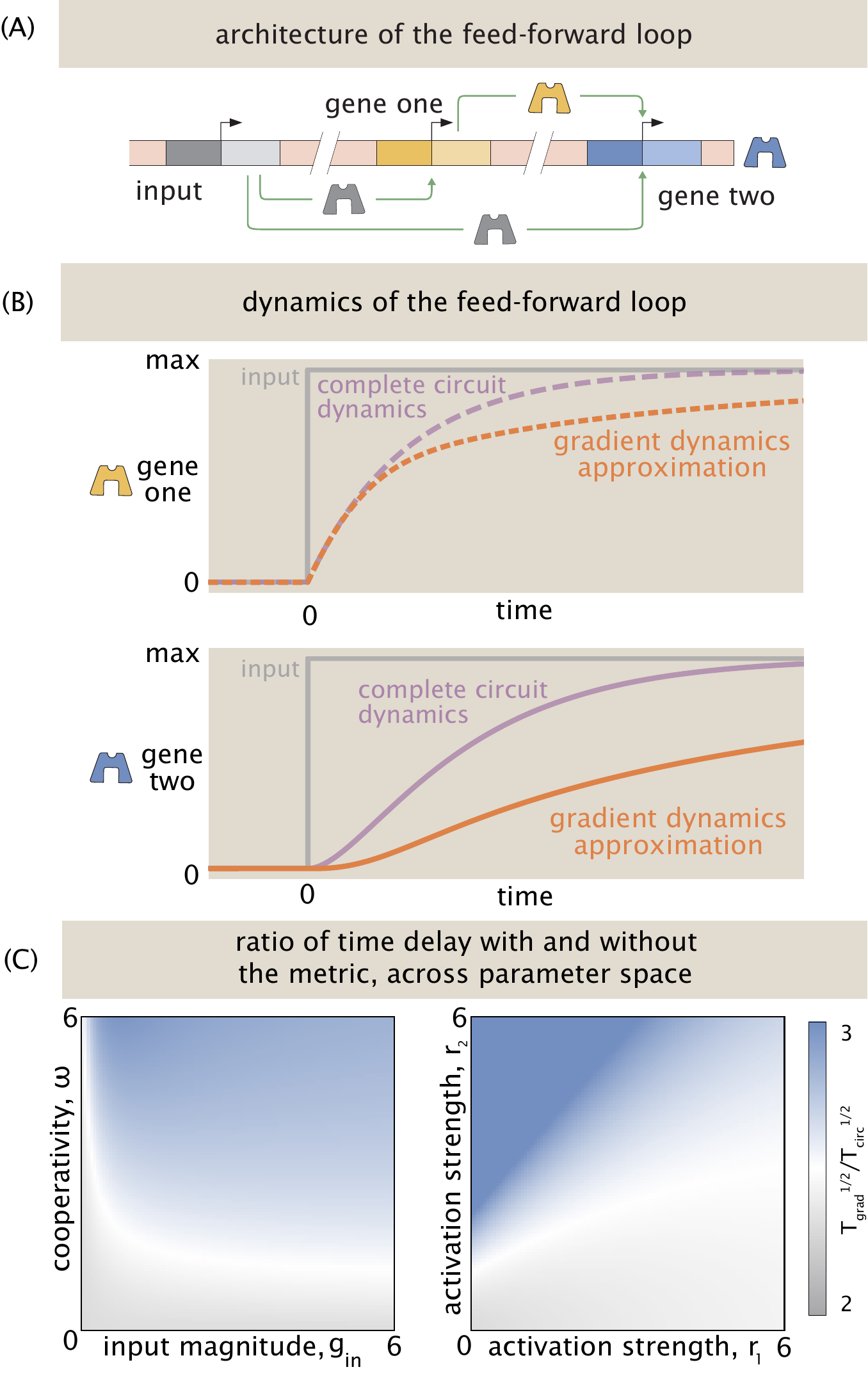}
    \caption{The gradient dynamics approximation exaggerate the response time of the (coherent, type I) feed-forward loop. (\textit{A}) Architecture of the feed-forward loop. (\textit{B}) Time series of genes in the circuit following an input signal. (\textit{C}) Across parameter space, the gradient dynamics approximation predicts a longer response, as measured by the time of the output (labeled gene two) to achieve its half maximum value. }
    \label{fig:7}
\end{figure}

As a final regulatory motif illustrating these concepts, we present the (coherent, type I) feed-forward loop. This motif is responsible for the essential function of ensuring that distinct genes express themselves at the appropriate times relative to each other; that is, it is frequently found within larger developmental networks to provide a regulated temporal program of gene expression \cite{Alon2006SystemsBiology}. It achieves this through an activation cascade of gene interactions and is displayed in Figure \ref{fig:7}(\textit{A}).

Mathematically, this motif is of interest in that the diagonal ansatz form for the metric we have been using thus far cannot be used to symmetrize its Jacobian matrix. The reason for this is that the feed-forward `loop' is actually a unidirectional series of interactions, meaning that $\partial \dot{g_1}/\partial g_2 = 0$ (where gene one, $g_1$, and gene two, $g_2$, are defined according to Figure \ref{fig:7}(\textit{A})); if we reference equation (20), we see that this sets one of the diagonal entries to zero so that the matrix is no longer positive definite. However, it is essential that a distance metric be positive definite so that $ |\textbf{g}|_G^2 = \textbf{g}^T G\textbf{g} = 0$ if and only if $\textbf{g} = 0$; further, in discussing dynamics provided by $G \dot{\textbf{g}} = - \nabla \varphi$, the lack of positive definiteness presents the possibility that $\nabla \varphi = 0$ does not imply $\dot{\textbf{g}} = 0$.

To confront these new structural demands, we derive a new metric for the feed forward loop.
Details of this derivation are given in \textcolor{blue}{\textit{SI Appendix} section S3}. In brief, if we let $K$ be the dissociation constant of each of the three proteins for their corresponding promoter, $\delta$ a decay rate, and we non-dimensionalize the interaction strengths so that $r_i = \tilde{r}_i/K\delta$, gene expression so that $g_i = \tilde{g}_i/K$, and time so that $t = \delta\tilde{t}$, we can state dynamic equations as

\begin{align}
    \dot{g_1} &= - g_1 + \frac{r_1 g_{\mathrm{in}}}{1 + g_{\mathrm{in}}} \label{eqn:FFL1}\\
    \dot{g_2} &= - g_2 + \frac{r_2 \omega g_\mathrm{in} g_1}{1 + g_\mathrm{in} + g_1 + \omega g_\mathrm{in}g_1}.
    \label{eqn:FFL}
\end{align}

Here we have taken $g_\mathrm{in}$ to be the expression of the input gene, $\omega$ to be the cooperativity of the input gene and the first activated gene at the second gene's promoter; we have implicitly assumed each transcription factor binds to another's promoter at only one site on the DNA. The applied metric for the feed forward loop depends on the function $\mathcal{G}(g_1)$ defined as 
\begin{align}
    \mathcal{G}(g_1) &= - \int_0^{g_1} \frac{|\nabla \times \dot{\textbf{g}}|}{\bar{g_1} - \tau} d\tau  \\  
    &= - \int_0^{g_1} \frac{r_2 \omega (1 + g_\mathrm{in})}{(\bar{g_1} - \tau)(1 + g_\mathrm{in} + \tau + \omega \tau)^2} d\tau.
\end{align}
Here, $\bar{g_1} = r_1 g_\mathrm{in}/(1 + g_\mathrm{in})$. Then the metric is
\begin{equation}
    G = \begin{pmatrix}
        1 + \mathcal{G}^2(g_1) & \mathcal{G}(g_1) \\
        \mathcal{G}(g_1) & 1
    \end{pmatrix}.
    \label{eq:newMetricFFL}
\end{equation}
This reduces exactly to the identity matrix when the original system (equations \ref{eqn:FFL1} - \ref{eqn:FFL}) is conservative as in that case $\mathcal{G}(g_1) = 0$. 

In this way the metric $G$ of Eq.~\ref{eq:newMetricFFL} multiplied by the dynamic equations (\ref{eqn:FFL1} - \ref{eqn:FFL}) produces gradient descent with the same qualitative features as in the original system, and we display the time series for these dynamics in Figure \ref{fig:7}(\textit{B}); further, the deviation from the original system increases with the magnitude of the dynamical asymmetry. In Figure \ref{fig:7}(\textit{C}), we display this deviation in the fold increase in the response time $T^{1/2}$ as a function of the parameters. The variation in this response time divergence with parameters can be rationalized by considering the original dynamical asymmetry (given by $\partial \dot{g_2}/\partial g_1$ computed from equation 31), which, for instance, increases linearly with $r_2$. That the deviation between the two models increases with increasing asymmetry is consistent with prior results (e.g., those discussed in section G) and suggests that the ability of one to approximate dynamics as strict gradient descent depends not only on whether the system is conservative as a binary statement, but also on the quantitative extent to which it is non-conservative (i.e. has dynamical asymmetry). For instance, genetic circuits with symmetric interaction parameters may well approximate gradient descent, though the success of the approximation varies as these trajectories tread gene expression space.

\section{Discussion}

Despite the complexity of an underlying regulatory network, gene expression trajectories occur through discrete steps \cite{enver2009stem} as the transcription of individual genes turn on or off, either in sequence (e.g. during embryonic development) or in response to an environmental change. This hierarchical structure supplies an intuitive justification for modeling cellular networks with a decision landscape, inviting one to model the outcomes instead of the mechanism. Further, a mathematical justification for this setting being metric-gradient has been presented by Smale and colleagues \cite{smale1961gradient, smale1967differentiable, thom1969topological}. Here, we have demonstrated how and to what extent this epigenetic landscape emerges naturally from a genetic circuit. Beyond, we have shown how the metric is an additional feature imposed by these circuits, and that this metric admits rich deterministic and stochastic contributions to the dynamics.

A diverse set of methods has been suggested for inferring landscapes from expression trajectories, either through the application of algebraic normal forms \cite{zeeman1976classification, saez2022statistically} or physically informed machine learning approaches \cite{Howe2024Learning}. These methods do not infer from flow cytometry measurements directly, but instead they classify expression profiles as being consistent with one of several discrete states or otherwise apply a low dimensional approximation. This is well posed to the extent that the landscape encodes essential information about the location of minima as well as the position of any separatrix which separates those minima; that is,  the landscape model can predict \textit{equilibrium behavior}.

However, our work suggests the paths and stochastic character (i.e. \textit{dynamical behavior}) of gene expression trajectories may not be representable as gradient descent in the original coordinates. This motivates new techniques for learning a metric or coordinate transformation alongside the decision landscape. Such a method could greatly expand the resolution at which one can capture regulatory networks. That is, it could be necessary for building predictive models for the paths of trajectories and their corresponding stochastic properties.

Further, our work demonstrates that the extent to which biological dynamics depart from a landscape prescription depends greatly upon the position in parameter or cell signaling space, as movement in this space may increase or decrease asymmetry in their governing dynamical equations. This moral can potentially inform experimentalists and synthetic biologists. Particularly for biochemical systems enriched by nonreciprocal and asymmetric regulatory couplings, nontrivial metrics may be integral to understand, predict, and design dynamics.

We have aimed to show how key features of gene regulatory dynamics are derivable from the metric-landscape re-writing of dynamical equations. For instance, with an analytical study culminating in equation (24) as well as in a numerical study reviewed in results section G, we show that the probability of gene expression trajectories, particularly those having to do with phenotype switching, depends on both a potential function and a metric. With the same general method of computing trajectory probabilities as a function of the negative exponential of the energy barrier height, one might apply this metric-landscape decomposition to compute the rate by which trajectories escape a particular attractor of a gene regulatory network; this in principle results in a new phenotype.

We have proposed dueling interpretations of the metric as both a viscosity and a coordinate transformation. These two views align with each other in the sense that the metric supplies new variables which describe not raw distance in gene expression space but instead how much energy is lost along a path. Prior work proposes such dissipation as an additive contribution to gradient descent \cite{Mochulska2025, Wang2008, Wang2011, Zhou2012}, but our work instead demonstrates how an explicitly computable metric accounts for curl in the dynamics.

Our study has limitations, inviting rich future work. We have presented a method for constructing metrics of regulatory networks; excluding our analysis of a general linear system, we focus upon two dimensional circuits. Solutions in higher dimensions will be of interest (e.g., three node loops). These solutions may be attained from the same general method for metric we present, which involves solving the equations $\partial_{x_j}\big[ \sum_k G_{ik}F^k \big] = \partial_{x_i} \big[\sum_k G_{jk}F^k \big]$ for a solution such that $G$ is symmetric positive definite. Here, $\textbf{F}$ is the vector field for a particular circuit. The solutions presented to this for two node circuits (e.g. the diagonal metric for mutual repression and activation) are not generally applicable in higher dimensions. We propose the construction of metrics for a wider range of genetic circuits as future work, and we suspect that movement towards this goal will aid in the construction of metric-informed statistical models.

Despite this, we expect the metric and potential to account for similar qualitative features in higher dimensions. As an important example recall that the rate $\dot{\varphi}$ at which the potential function decreases over trajectories is set by $\dot{\varphi} = - (\nabla \varphi)^T G^{-1} \nabla \varphi \leq 0$; this implies that the metric generically modulates the decay time of trajectories as they approach an attractor. Further, we know that surpassing a `ridge' in $\varphi$ would require at least in short time increasing the value of $\varphi$, which may only happen in the presence of noise. Along this line of reasoning, in any dimension the potential function will set the locations of basins of attraction and the corresponding minima. We expect the metric to generally play the same role in higher dimensions for shaping the qualitative features discussed, including those having to do with relaxation times, trajectory paths, and setting noise statistics. These findings attest to how cells may use features beyond landscape flows to execute their sophisticated regulatory behaviors.

\section{Acknowledgements}
J.L. would like to thank David Darrow and Chance Bowman for their feedback on the manuscript as well as helpful discussions relating to geometry. We would also like to thank Aleksandra Walczak and Thierry Mora for insightful discussions relating to metric construction for gene regulatory networks, and Pankaj Mehta for incisive conversations about regulation and Hopfield models. We thank grants from the NSF (Grant No. DMS-2235451) and
Simons Foundation (Grant No. MPTMPS-00005320) to the
NSF-Simons National Institute for Theory and Mathematics
in Biology (NITMB); the Chan Zuckerberg Initiative DAF
(Grant No. DAF2023-329587), an advised fund of the Silicon
Valley Community Foundation; and grants from the NSF
(Grant No. PHY-1748958) and the Gordon and Betty Moore
Foundation (Grant No. 2919.02) to the Kavli Institute for
Theoretical Physics (M.M.). This work is also supported by  the National Institutes of Health under Award Number R35GM118043. The content is solely the responsibility of the authors and does not necessarily represent the official views of the National Institutes of Health (R.P.).
\section{Data Availability}

All code used to reproduce figures may be found at \href{https://github.com/JoeLandsittel37/diffGeometryGRN}{https://github.com/JoeLandsittel37/diffGeometryGRN}. Gene expression trajectories applied in \textcolor{blue}{\textit{SI Appendix} section S4} are provided by Lugagne \textit{et. al.} \cite{lugagne2017balancing}.

\bibliography{apssamp}%




\end{document}


\preprint{APS/123-QED}

\title{Supplementary Information: A differential geometry of gene regulatory networks}%

\author{Joseph A. Landsittel}
\email{landsittel@u.northwestern.edu}
\affiliation{Department of Engineering Science and Applied Mathematics
 Northwestern University, Evanston, Illinois 60208}
   \affiliation{Department of Mechanical Engineering
 Yale University, New Haven, Connecticut 06520}

\author{Gabriel L. Salmon}
\altaffiliation{J.A.L. and G.L.S. contributed equally to this work.}
\affiliation{NSF-Simons National Institute for Theory and Mathematics in Biology, Chicago, IL 60611}

\author{Rob Phillips}
\email{phillips@pboc.caltech.edu}
\affiliation{Department of Physics, California Institute of Technology, Pasadena, California 91125}
\affiliation{Division of Biology and Biological Engineering, California Institute of Technology, Pasadena, California 91125}

\author{Madhav Mani}
\email{m.mani@imperial.ac.uk}
\affiliation{Deparment of Mathematics, Imperial College London, London, UK SW72AZ}
\affiliation{Department of Engineering Science and Applied Mathematics
 Northwestern University, Evanston, Illinois 60208}
 \affiliation{National Institute for Theory and Mathematics in Biology, Chicago, IL 60611}
\date{\today}

\maketitle

\renewcommand{\thefigure}{S\arabic{figure}}
\renewcommand{\thetable}{S\arabic{table}}
\renewcommand{\theequation}{S\arabic{equation}}
\setcounter{figure}{0}
\setcounter{table}{0}
\setcounter{equation}{0}


\section{Metric-gradient (or gradient-like) dynamical systems}

It is often desirable to study systems which we call structurally stable, meaning any `nearby' system has the same qualitative behavior \cite{guckenheimer1983nonlinear}. This robustness is of particular interest in biology where noise is a ubiquitous source of perturbation. In this sense Waddington pictured paths across developmental landscapes being sufficiently canalized. Here we will discuss the properties of a system which may be depicted as gradient like and see that this is a special case of structural stability.

Mathematically we speak about this in term's of a particle's flow $\phi_t(x)$ (position at time $t$ when initalized at $x$) and fixed points $\phi_t(\bar{x}) = \bar{x}$. We say that the stable and unstable manifolds of $\bar{x}$ are given by $W^s$ and $W^u$ where $x \in W^s(\bar{x})$ implies $\phi^t(x)$ approaches $\bar{x}$ as $t\to\infty$ and similarly $x \in W^u(\bar{x})$ implies $\phi^t(x)$ approaches $\bar{x}$ as $t\to-\infty$.

Let $\phi_t(x)$ be the position of a particle whose initial condition was $x$ but is subject to a flow for time $t$. Further let $\bar{x}$ be a fixed point of the system (i.e. $\phi_t(\bar{x}) = \bar{x}$ for all $t \geq 0$). We say that the stable and unstable manifolds of $\bar{x}$ are given by $W^s$ and $W^u$ where $x \in W^s(\bar{x})$ implies $\phi^t(x)$ approaches $\bar{x}$ as $t\to\infty$ and similarly $x \in W^u(\bar{x})$ implies $\phi^t(x)$ approaches $\bar{x}$ as $t\to-\infty$.

The criteria for structural stability is that the flow excludes any behavior which can be undone by an arbitrarily small perturbation; there are three of such artifacts to be avoided. For one, fixed points and periodic orbits must be finite in number and not be hyperbolic (i.e. their linearization must not have a zero eigenvalue). Second, there must not be any trajectories connecting two saddle points. Lastly, the \textit{non-wandering} points, those which remain near themselves or otherwise periodically approach themselves for arbitrarily large time, must either be fixed points or periodic orbits. 

A stronger condition is for the system to be \textit{Morse-Smale}. These systems are structurally stable and they also have the property that any intersections between stable and unstable manifolds are transverse (i.e. non-tangent) \cite{guckenheimer1983nonlinear, smale1967differentiable}. Rand \textit{et al} \cite{rand2021geometry} provide an argument that systems emerging from regulatory dynamics satisfy the Morse-Smale assumptions. Importantly, any Morse-Smale flow lacking periodic orbits will admit an energy-like \textit{Lyapunov function} whose value decreases along trajectories \cite{smale1961gradient, meyer1968energy}. It is the Lyapunov function which has been suggested to fill the role of an epigenetic landscape (and those systems admiting a Lyapunov function are the ones we call gradient like); however, that function itself is not sufficient to specify dynamics. The addition of a metric resolves this.

Hence there is naturally a distinction between the gradient like system and the purely gradient system, where the latter must be curl free. However, it has been suggested, with some success \cite{saez2022statistically, Howe2024Learning}, that one might still impose strict gradient dynamics upon a system which is only gradient like. Indeed, the equilibrium of both classes of systems can be found at the minima of a potential well. The role of the metric in shaping regulatory dynamics has not been studied outside the present work. 

\section{Connections to Existing Work}
Here we highlight a small, necessarily-incomplete selection of existing works that probe developmental landscapes and dynamics and highlight how the present work departs from these wonderful analyses. We stress that while we may refer to contrasts between the present work and these studies, often the reason that such papers did not do something is simply because this is not what they set out to do. 

First, we share two foundational papers which discuss Morse-Smale dynamical systems theory and its relation to the dynamics of gene expression.
\begin{enumerate}
    \item ``Geometry of gene regulatory dynamics.'' David Rand, Archishman Raju, Meritxell Sáez, Francis Corson, and Eric Siggia.\cite{rand2021geometry}.
    \item ``Dynamical landscapes of cell fate decisions.'' Meritxell Sáez, James Briscoe, and David Rand \cite{Saez2022royal}.
\end{enumerate}
These papers contextualize gene regulation as being consistent with a metric-gradient decomposition. Particularly, Sáez \textit{et. al.} \cite{Saez2022royal} consider the impact of constant metrics on the dynamics prescribed by gradient descent with an algebraic normal form, and they demonstrate how this metric can modulate the position of unstable manifolds. Our work differs from these in that we derive metrics that are not constant over state, parameter, or concentration spaces for the purpose of exactly decomposing gene regulatory networks for key motifs, and probe their functional consequences relevant to biology. 

Next we share five papers which explicitly fit models of epigenetic landscapes to predict experimental trajectories of gene expression. 
\begin{enumerate}
    \item ``Statistically derived geometry landscape capture principles of decision-making dynamics during cell fate transitions.'' Meritxell Sáez, Robert Blassberg, Elena Camacho-Aguilar, Eric Siggia, David A. Rand, and James Briscoe \cite{saez2022statistically}.
    \item ``Reconstructing waddington's landscape from data.'' Dillon J. Cislo, M. Joaquina Delás, James Briscoe, and Eric Siggia \cite{cislo2025reconstructing}.
    \item ``Generative epigenetic landscapes map the topology and topography of cell fates.'' Victoria Mochulska and Paul François \cite{Mochulska2025}.
    \item ``Learning geometric models for developmental dynamics.'' Addison Howe and Madhav Mani \cite{Howe2024Learning}.
    \item ``Dynamic Landscape Analysis of cell fate decisions provides predictive models of neural development from single-cell data.'' Marine Fontaine, M. Joaquina Delás, Meritxell Sáez, Rory J. Maizels, Elizabeth Finnie, James Briscoe, and David Rand. \cite{Fontaine2026}.
\end{enumerate}
These five papers use a variety of techniques to develop statistical models for gene expression trajectories in the context of development. Our work differs from them primarily in the sense that the goal of the present work is not to develop a predictive model; however more concretely, none of these five works consider the influence of a non-constant metric in shaping dynamics. Nearest to our work in spirit, Mochulska and François \cite{Mochulska2025} do consider the role of non-gradient forces in shaping certain dynamics, though they approach this with the addition of an additive rotational `module' and not a metric.

Of a similar spirit to that approach, here are three theory papers which explicitly quantify developmental dynamics as deviating from strict gradient descent; however not unlike Mochulska and François \cite{Mochulska2025}, they do this through the addition of a dissipation or curl term and not with a metric. 
\begin{enumerate}
    \item ``Potential landscape and flux framework of nonequilibrium networks: Robustness, dissipation, and coherence of biochemical oscillations.''   Jin Wang, Li Xu, and Erkang Wang \cite{Wang2008}.
    \item ``Quantifying the Waddington landscape and biological paths for development and differentiation.''  Jin Wang, Kun Zhang, Li Xu, and Erkang Wang \cite{Wang2011}.
    \item ``Quasi-potential landscape in complex
multi-stable systems.'' Joseph Zhou, M. D. S. Aliyu, Erik Aurell, and Sui Huang. \cite{Zhou2012}
\end{enumerate}
We end by acknowledging an additional paper which reviews the role of noise in cellular decision making and argues for revisions to the use and public understanding of Waddington's landscape. 
\begin{enumerate}
    \item ``Cellular Decision-Making and Biological Noise: From Microbes to Mammals.'' Gábor Balázsi, Alexander van Oudenaarden, and  James J Collins \cite{Balazsi2011}. (see in particular Fig. 1)
\end{enumerate}

\section{Proofs and Derivations}

\subsection{A perturbative expansion of the linear system for small asymmetry}

In results section A we proposed a linear system as an example which can be rewritten as in terms of metric weighted gradient descent. There are three strengths of this example. For one, it applies in any dimension hence suggesting there is nothing special about two dimensions for this kind of analysis. Second, dynamical asymmetries are readily visible in that for $\dot{\textbf{x}} = A\textbf{x}$, $A$ itself is the Jacobian matrix. Thirdly, one can explicitly compute an expression for the deviation of the metric from identity as these dynamical asymmetries increase. Recall that the proposed metric was $G = V^{-T}V^{-1}$, which is necessarily identity if $V$ is orthogonal, i.e., if $A$ is symmetric. Any deviation from orthogonality is equivalent to a deviation between the strict gradient system and the original dynamics. 

The statement that $G = V^{-T}V^{-1}$ is a valid metric is equivalent to saying that $GA = V^{-T}V^{-1} A$ is a symmetric matrix. As $A$ may be diagonalized as $A = V \Lambda V^{-1}$, we have that $GA = V^{-T}V^{-1}V \Lambda V^{-1} = V^{-T} \Lambda V^{-1}$, which is necessarily symmetric due to its structure with a matrix multiplied by a diagonal matrix and its own transpose. The potential function must satisfy $GA\bm{x} = - \nabla \varphi$, and $\varphi = -\textbf{x}^T GA \textbf{x}/2$ can be found by integrating each side, which is especially clear with differentiation
\begin{align}
    \varphi &= - \bm{x}^T GA \bm{x} /2
    = -\sum_{i,j} (GA)_{ij} x_i x_j /2\\
    -\frac{\partial \varphi}{\partial x_i} &= \sum_j (GA)_{ij} x_j
    = GA x_i. 
\end{align}

To derive equations (5 - 6), take $A = S + \varepsilon N$, where $S$ is its symmetric part $S = (A + A^T)/2$ and $\varepsilon N$ its antisymmetric part $\varepsilon N = (A - A^T)/2$; $\varepsilon$, the magnitude of the asymmetry, is assumed to be small. Assume that $A$ has eigenvalues and eigenvectors given by
\begin{align}
    \lambda_i &= \lambda_i^0 + \varepsilon \lambda_i^1 + \mathcal{O}(\varepsilon^2)\\
    v_i &= v_i^0 + \varepsilon v_i^1 + \mathcal{O}(\varepsilon^2).
\end{align}
Here, $\lambda_i^0$ and $v_i^0$ are the eigenvalues, vectors of $S$. The next step is to substitute this expansion into the definition of an eigenvalue, eigenvector pair. 
\begin{align}
    (A - \lambda_iI)v_i &= 0\\
    ((S - \lambda_i^0I) + \varepsilon (N - \lambda_i^1 I))(v_i^0 + \varepsilon v_i^1) &=0
\end{align}
We can simplify equation (S6) as the zeroth order terms are eigenvalues, vectors of $S$; further, we neglect $\mathcal{O}(\varepsilon^2)$. The $\mathcal{O}(\varepsilon)$ expression is
\begin{align}
    S v_i^1 - \lambda_i^0 v_i^1 =\lambda_i^1v_i^0 - Nv_i^0. 
\end{align}
The next step is to rewrite $v_i^1$ as a linear combination of the eigenvectors of $S$, $v_i^1 = \sum_{k\neq i} c^k v_k^0$; this is of course acceptable given that $S$'s symmetry implies these are orthonormal. We have the freedom to set $c_i = 0$ as that term otherwise evaporates on the left hand side of (S7). 

Now we are positioned to compute the $\mathcal{O}(\varepsilon)$ terms. First, project each side of equation (S7) onto $v_i^0$ to reveal that
\begin{align}
    \sum c^k (S - \lambda_i^0) (v_i^0)^Tv_k^0 &= \lambda_i^1 (v_i^0)^Tv_i^0 - (v_i^0)^T Nv_i^0 \\
    \implies \lambda_i^1 &= (v_i^0)^T Nv_i^0
\end{align}
Continuing with this logic, projecting each side of (S7) onto $v_k^0$ for any $k \neq i$ leads to
\begin{align}
    c^k (S - \lambda_i^0 I) (v_k^0)^Tv_k^0 &= \lambda_i^1 (v_k^0)^Tv_i^0 - (v_k^0)^T Nv_i^0\\
    c^k (\lambda_k^0 - \lambda_i^0) v_k^0 &= - (v_k^0)^T N v_i^0\\
    \implies c^k & = - \frac{(v_k^0)^T N v_i^0}{\lambda_k^0 - \lambda_i^0}\\
    \implies v_i &= v_i^0 + \varepsilon\frac{(v_i^0)^T N v_k^0}{\lambda_k^0 - \lambda_i^0}
\end{align}
Computing $v_i^Tv_j$ and redefining the eigenvalues and eigenvectors of $S$ to drop the superscripts leads one to equations (5 - 6).

\subsection{Proof that equation (23) is minimized by trajectories}

We claim that the energy given by
\begin{align}
    \mathcal{E}[\bm{g}]  &= \int |\nabla \varphi|_{G^{-1}} d\bm{s}\\
    &= \int |\nabla \varphi|_{G^{-1}}|\dot{\bm{g}}|_G dt 
\end{align}
is minimized by trajectories which obey $ G\dot{g} = - \nabla \varphi$. To first see that it is an energy, notice that each of the arguments within a square root has units of power, or energy per unit time; hence, taking their geometric mean and integrating with respect to time will return an energy.

While this is form of problem is typically solved with the Euler-Lagrange equations, this specific example may be proven more simply without it.

Observe that the argument of the integral is greater than the total rate at which $\varphi$ decreases. 
\begin{align}
    |\frac{d\varphi}{dt}| &= \nabla \varphi^T \dot{\bm{g}}\\
    &= |\nabla \varphi^T G^{-1/2}G^{1/2} \dot{\bm{g}}|\\
    &= |(G^{-1/2}\nabla \varphi)^T (G^{1/2} \dot{\bm{g}})|
\end{align}
Proceed by applying the Cauchy-Schwarz inequality. 
\begin{align}
    |\frac{d\varphi}{dt}| &\leq \sqrt{\nabla \varphi^T G^{-1}\nabla \varphi}\sqrt{\dot{\bm{g}}^T G \dot{\bm{g}}}\\
    &= |\nabla \varphi|_{G^{-1}}|\dot{\bm{g}}|_G
\end{align}
This result is useful in that it leads to a second inequality.
\begin{align}
    \mathcal{E}[\bm{g}] &= \int |\nabla \varphi|_{G^{-1}}|\dot{\bm{g}}|_G dt \\
    &\geq \int |\frac{\partial \varphi}{\partial t}| dt\\ 
    &\geq | \int \frac{\partial \varphi}{\partial t} dt | \\
    &= |\varphi(\bm{g_f}) - \varphi(\bm{g_0})| = \varphi(\bm{g_0}) - \varphi(\bm{g_f})
\end{align}
This demonstrates that the energy difference between the initial and terminal states is a lower bound on the outputs of the energy functional. The final step of the proof is to compute the cost of the trajectory given by the circuit dynamics $G \dot{\bm{g_\star}} = - \nabla \varphi$. 
\begin{align}
    \mathcal{E}[\bm{g}_\star] &= \int \sqrt{(\nabla \varphi^T G^{-1} \nabla \varphi) (\dot{\bm{g}_\star}^T G \dot{\bm{g}_\star}}) dt \\
    &= \int \sqrt{\nabla \varphi^T G^{-1} \nabla \varphi (-G^{-1} \nabla \varphi)^T G (G^{-1}\nabla \varphi) } dt\\
    &= \int \nabla \varphi^T G^{-1} \nabla \varphi dt \\
    &= \int -\frac{d\varphi}{dt} dt \\
    &= \varphi(\bm{g_0}) - \varphi(\bm{g_f})
\end{align}
Hence, trajectories given by the circuit dynamics (i.e. metric modulated gradient descent) achieve the minimum of the energy functional.

\subsection{Derivation of path probabilities}

Traditionally the probability that a parameterized curve is realized by a dynamical system $\dot{\bm{x}} = \bm{F}(\bm{x})$ is computed according to the Freidlin–Wentzell action, 
\begin{equation}
    \mathcal{S}_{FW} = \int (\dot{\bm{x}} -\bm{F}(\bm{x}))^T D^{-1} (\dot{\bm{x}} -\bm{F}(\bm{x})) dt.
\end{equation}
Here, $D$ is a diffusion tensor determining the statistics of stochastic trajectories. For our case we may take $D = \epsilon G^{-1}$, which is sensible to the extent that $G$ is analogized to be a viscosity tensor. If the generating system is $\bm{\dot{x}} = - G^{-1}\nabla \varphi$ then the probability of a given path is taken as
\begin{align}
    \mathcal{P}[\bm{x}(t), \dot{\bm{x}}(t)] &\sim \exp \mathcal{S}_{FW} \\
    &= \exp \bigg[\frac{-1}{4\epsilon} \int (\dot{x} - G^{-1}\nabla \varphi)^TG(\dot{x} - G^{-1}\nabla \varphi) dt \bigg]\\
    &= \exp \bigg[ \frac{-1}{4\epsilon}\int|\dot{x}|_G^2 - 2 \nabla \varphi^T \dot{x} + |\nabla \varphi|_{G^{-1}}^2 dt \bigg]  \\
    &= \exp \bigg[\frac{-1}{4\epsilon} \int |\dot{x}|_G + \frac{|\nabla \varphi|_{G^{-1}}^2}{|\dot{x}|_G} ds   - \frac{1}{2\epsilon} \Delta \varphi  \bigg]. 
\end{align}
Note that we take the path length to be $ds = |\dot{x}|_G dt$. Here we computed probability according to the WKB ansatz and simplified. Importantly, this is not the probability that a path is realized but instead the probability that a \textit{parameterized path} is. Said differently, there is a distinction between these two in that only the latter accounts for the time required to traverse the path. If only the curve traced is of interest and not the time parametrization, then we can optimize over all possible velocities. Taking a derivative with respect to velocity ($|\dot{x}|_G$) reveals that the integrand of (S34) has an extrema at $|\dot{x}|_G = |\nabla \varphi|_{G^{-1}}$; substituting this in for the velocity let us return to speaking of only path probabilities and not the probability of traversing a path at a particular rate, i.e.,
\begin{equation}
    \mathcal{P}[\bm{x}(t)] \sim \exp\bigg[-\frac{1}{2\epsilon}\int |\nabla \varphi|_{G^{-1}} ds  - \frac{1}{2\epsilon} \Delta \varphi \bigg].
\end{equation}
This motivates our definition of $\mathcal{E}$ as it is given in equation (23). The next step is to substitute that definition into (S35) and recall that $\mathcal{E} = \Delta \varphi$ for the curve traced by $G\bm{\dot{x}} = - \nabla \varphi$, which leads one to equation (24). 

\subsection{Derivation of metric for the Feed Forward Loop}

The feed-forward loop (FFL) demonstrates that the metric given by equation (20) is not a one size fits all choice but it instead assumes interactions between genes to be two directional. As discussed, the lack of pairwise interactions eliminates positive-definiteness. The solution for the FFL is to construct a new, non-diagonal metric as follows. Consider dynamics given by:
\begin{align}
    \dot{g_1} &= - g_1 + \bar{g_1}\\
    \dot{g_2} &= - g_2 + f(g_1).
\end{align}
Note that the curl of this system is given by $|\nabla \times \dot{\textbf{g}}| = f'(g_1)$. The condition for a metric to symmetrise the jacobian matrix is given by:
\begin{align}
    &\frac{\partial}{\partial g_2}\bigg[G_{11}(-g_1 + \bar{g_1})+ G_{12} (-g_2 + f(g_1))\bigg] \\= &\frac{\partial}{\partial g_1}\bigg[G_{12} (-g_1 + \bar{g_1}) + G_{22} (-g_2 + f(g_1))\bigg].
    \label{eqn:constraint}
\end{align}
To proceed we select a simplifying ansatz that $G_{11} = 1$, $G_{22} = 1$, $G_{12} = \mathcal{G}(g_1)$. Setting the diagonal entries to one is motivated by our desire to find a metric which approximates identity; however, we observe that $G_{11}$ may be any function of $g_1$ and the equation \ref{eqn:constraint} is still satisfied. Proceeding reveals a definition for $\mathcal{G}(g_1)$ as
\begin{equation}
    \mathcal{G}(g_1) = - \int_0^{g_1} \frac{f'(\tau)}{\bar{g_1} - \tau} d\tau.
\end{equation}
Though the singularity may appear concerning, for an initial condition where $g_1 \neq \bar{g_1}$, $g_1 = \bar{g_1}$ will never be strictly true. Further, we see that since the curl is given by the derivative of $f$, the non-diagonal entries will reduce to zero in the case of zero curl.

A problem is that one eigenvalue, $\lambda_- = 1 - \mathcal{G}^2(g_1)$ is potentially negative so our choice of metric is not yet positive definite. Recall that $G_{11}$ may be any function of $g_1$, so one may inflate it to $G_{11} = 1 + \mathcal{G}^2(g_1)$ and equation \ref{eqn:constraint} is still satisfied. This choice conveniently ensures that the metric is positive definite (the argument follows from Slyvester's critereon). The corresponding potential function can be found by integrating and matching terms as is usual, 
\begin{align}
    &\varphi = \frac{z^2}{2}-z\mathcal{G}(y)(-y + K) - zf(y)\\ &- \int_0^y (1 + \mathcal{G}^2(\tau))(-\tau + K) + \mathcal{G}(y)f(\tau)d\tau.
\end{align}

\section{An empirical study of the toggle switch}

Proceeding, we wish to apply our approach to real data and assess the importance of the metric in inference. Both the strict gradient descent and the complete circuit models have an equal ability to set the locations of fixed points and their corresponding basins of attraction; however, we have seen thus far that the metric informs features of the dynamics, including the paths of trajectories and their ability to escape a basin. With these factors in mind we will aim to address the extent to which a strict gradient descent approximation is sufficient in fitting dynamics.

\begin{figure}[b!]
    \centering
    \includegraphics[width=0.6 \linewidth]{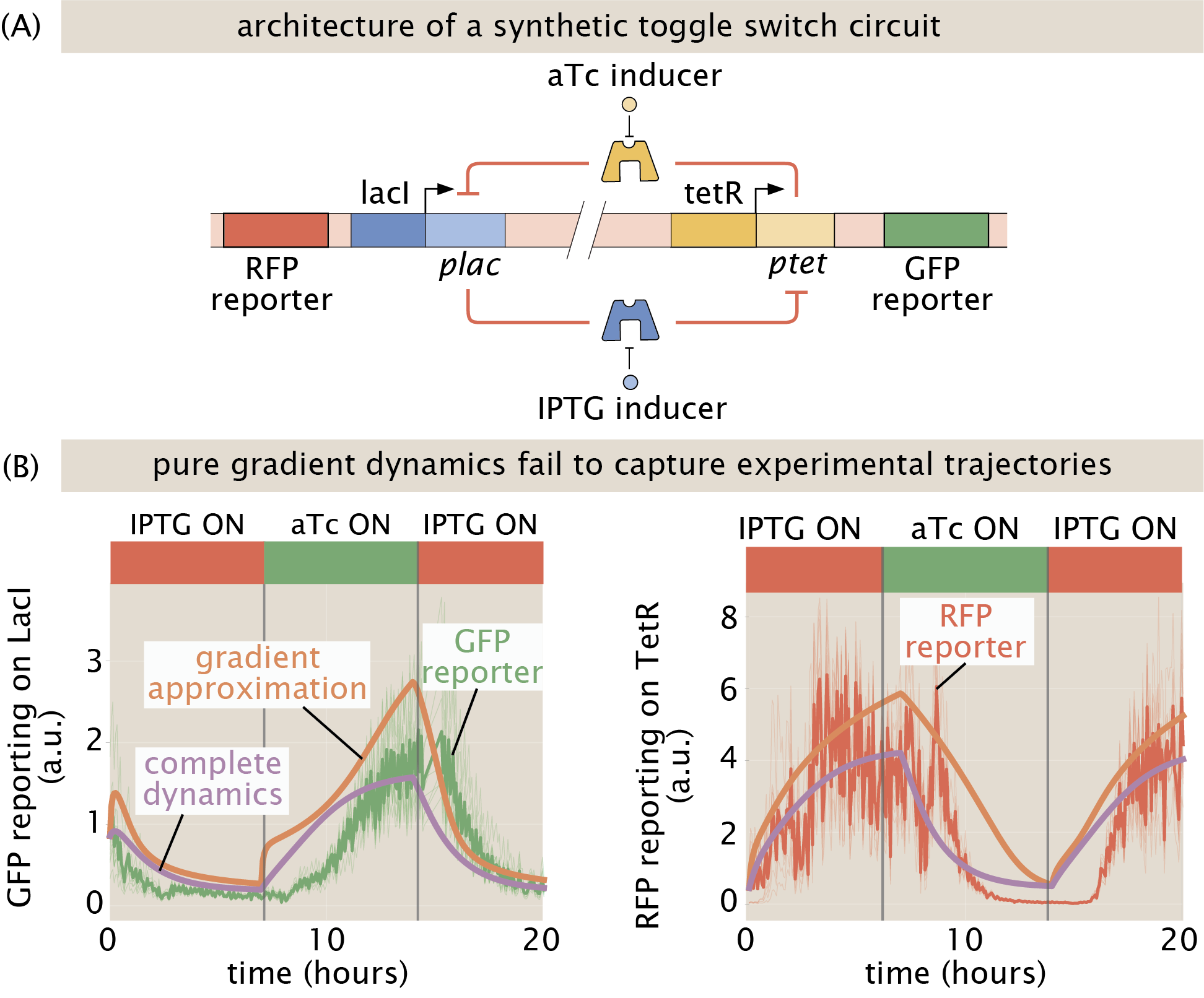}
    \caption{We revisit Lugagne \textit{et al.} \cite{lugagne2017balancing} to assess the approximation of gradient dynamics. (\textit{A}) The experimental set up is that of a synthetic toggle switch implemented in \textit{E. coli} with reporter fluorescence. For a collection of datasets, a signal profile of IPTG and aTc is prescribed, (\textit{B}) and the fluorescent dynamics are recorded. We record the abilities with (purple) and without (orange) the metric to predict subsequent data.}
    \label{fig:5}
\end{figure}

We will make use of this by revisiting data collected in Lugagne \textit{et al.} \cite{lugagne2017balancing}. Here, \textit{TetR} and \textit{lacI} mutually repress each other, and the inducer molecules aTc and IPTG, respectively, deactivate each protein. Green florescent (GFP) and red florescent (RFP) proteins record the presence of either gene (see Figure \ref{fig:5}). 

\begin{figure}[h!]
    \centering
    \includegraphics[width=0.6\linewidth]{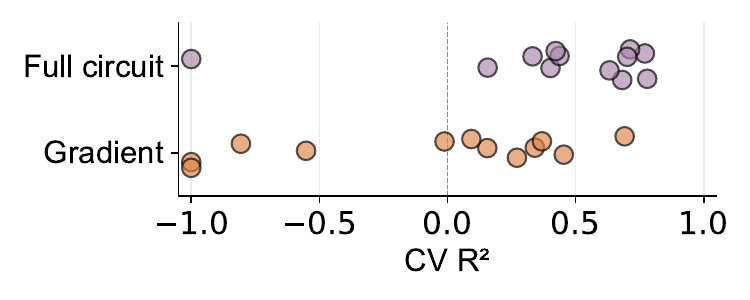}
    \caption{We report the results of a leave one out cross validation; each point represents model performance when on unseen data when each signal profile is independently held out.}
    \label{fig:cross_validate}
\end{figure}

We apply the thermodynamic model of mutual repression equations (15 - 16) and strict gradient descent equivalent along the potential given by equation (21), fit interaction strengths $r_1$ and $r_2$, and cross validate using dynamics from six distinct signal profiles. We consider the comparison `fair' in the sense that each model has two fit parameters and an equal ability to distribute attractors in the phase plane. In Figure \ref{fig:5} (\textit{B}) we display trajectories and fitted dynamics for an alternating signal profile. We find that particularly when applied to test data, the model which enforces strict gradient descent consistently underperforms in matching the paths of cell fate trajectories (see Appendix C for assessments of model performance as well as selected parameter values). 

It has been suggested as a future goal that one might develop tools to `directly link' gene expression measurements to a landscape model \cite{saez2022statistically}; in this way, predictions from that model would reflect cell state transitions at higher resolution. This would be a reconstruction of \textit{dynamics}, which has analogously been successful outside of the context of landscapes through application of single-cell gene expression data \cite{nitzan2019gene}. Further it would be a departure from current methods in building predictive, landscape models which instead rely on classifying data into `occupancy states' \cite{saez2022statistically} or performing low dimensional approximations \cite{Howe2024Learning}. Given the comparative failure of gradient descent to predict the paths of gene expression trajectories, our work suggests that these current methods for processing data play an essential role in defining the scope of a model's prediction. That is, predicting the raw time series of gene expression may be out of the scope of what is expected from gradient descent, but predicting \textit{equilibrium} behavior such as the ultimate cell state distribution following induction by a signal profile remains predictable by a landscape. Directly linking gene expression trajectories to a landscape may require new methods; particularly, inferring a metric from data alongside the landscape is an attractive future direction.

Our empirical study relating to the toggle switch relies upon several assumptions. The role of signaling molecules was accounted for by the MWC model (equation 14), where binding affinities for each signal $K_A^i$ were given as the half maximum concentration for the corresponding signal, and $K_I^i = K_A^i/100$ so that $p(s\to\infty) = 0.01$; that is, we suggest that there is a small probability either repressor is active in the limit of high signaling. We select the energy difference between the bound and unbound states of the signal ($\epsilon$) to be $\epsilon = 4 k_b T$. Further, when applying the mutual repression model in equations (15 - 16), we select $K_i$ to be the half maximum value of the corresponding repressor. As in \cite{lugagne2017balancing} we pick $\delta = 0.0004 s^{-1}$ to reflect the cell cycle time scale (42 minutes); this assumes dilution to operate on a faster time scale than degradation. This model implicitly assumes no cooperative in binding (i.e. $\omega = 1$). This leaves two parameters, the rates of repression $r_1$ and $r_2$, left to be fit from a regression. The corresponding gradient dynamics are given by $\dot{\textbf{g}} = - \nabla \varphi$ where $\varphi$ is constructed from  equation (21) with $\dot{\textbf{g}}$ given by equations 15 - 16. 

We assess model performance with a leave one out cross validation where simulated prediction are compared with recorded fluorescent trajectories. In Figure \ref{fig:cross_validate} we report the results the model given by equations (15 - 16) and the strict gradient approximation $\dot{\textbf{g}} = - \nabla \varphi$. We find that, relative to the complete circuit, the gradient model only inconsistently predicts the paths of trajectories.

\section{A linear analysis of mutual activation}

\begin{figure*}[t!]
    \centering
    \includegraphics[width=0.8\linewidth]{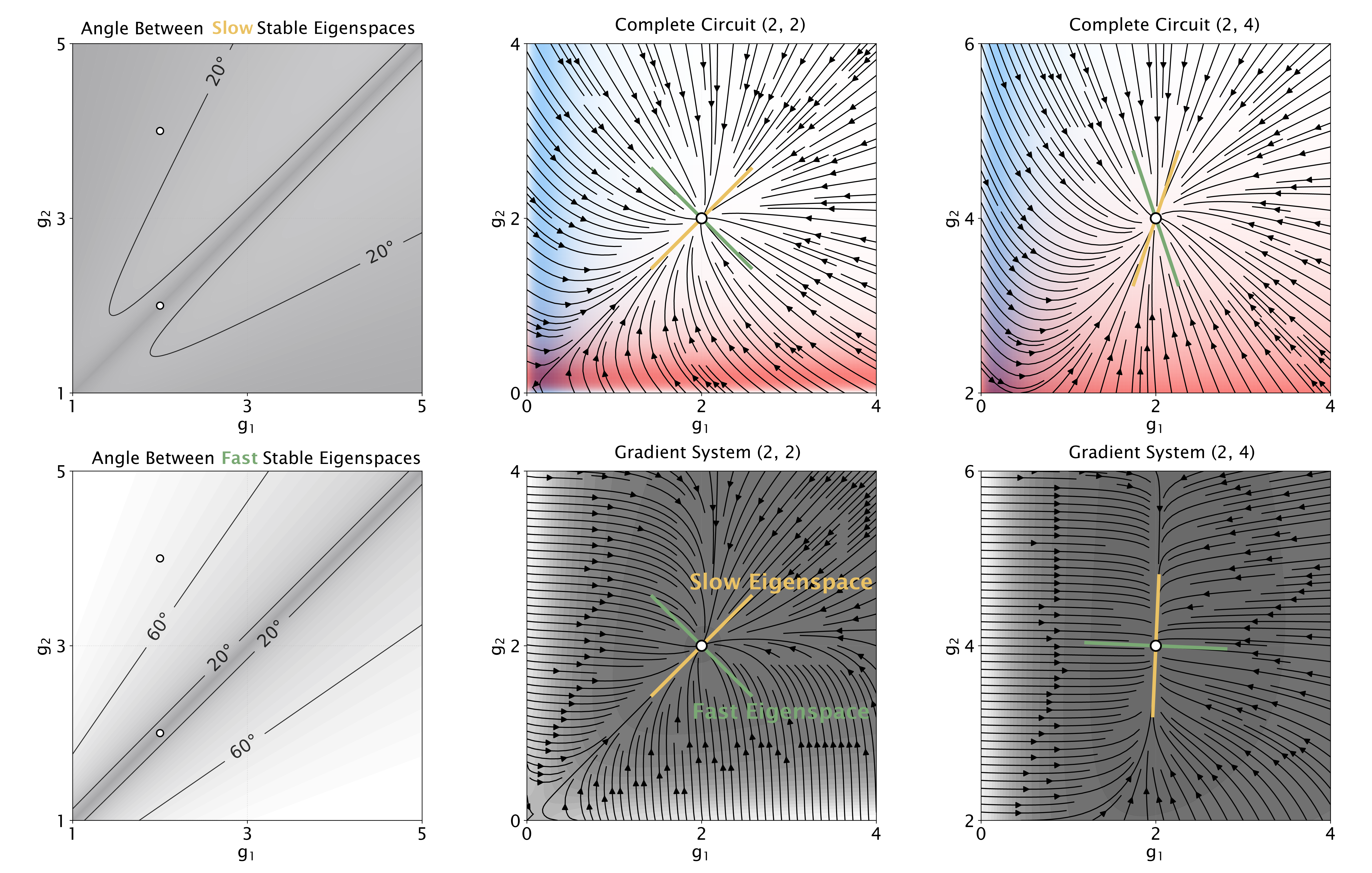}
    \caption{We perform a linear analysis about the nontrivial fixed point in mutual activation (equations 17-18) to study the metric's influence over stable manifolds. (LEFT) The angle separating the eigenspaces of the fixed point from either system as a function of that fixed point's position in space (as set by parameter values, $r_1$ and $r_2$). We see that the rotation angle of either space is relatively small along $g_1 = g_2$ where dynamics are comparatively symmetric. (CENTER and RIGHT) trajectory flows for the complete circuit model and the gradient model near the fixed point. The fast eigenspace is shown in green, the slow eigenspace in yellow.  }
    \label{fig:linear}
\end{figure*}

With the aim of further visualizing the role of the metric, we perform a local analysis of the dynamics; that is, we display the paths by which trajectories descend towards those points for cases where the metric is present and neglected. To do so we will again consider the thermodynamic model of mutual activation given by eqn. 17-18 of the main text. We particularly wish to study its nontrivial fixed point. We observe that there is a mapping from parameter space ($r_1$, $r_2$) to expression space ($g_1$, $g_2$); for any positive position there is a set of parameters such that that position is a fixed point. 

In Figure \ref{fig:linear} we perform a linear analysis of that system for fixed points placed across gene expression space. We display both the \textit{slow} (yellow) and \textit{fast} (green) stable eigenspaces, which are the tangent spaces to the fixed point's two stable manifolds. The designation of fast or slow is a consequence of the relative magnitude of the corresponding eigenvalue; the result is that trajectories may initially decay along the fast eigenspace, but they eventually reach the slow eigenspace before their final descent toward the fixed point. 

We observe that the eigenspaces are equivalent in any symmetric case where the fixed point lies along $g_1 = g_2$. We provide an example portrait of trjaectories for this case for both strict gradient descent and the complete circuit model. Indeed, while the direction of final descent towards the fixed point is equivalent (in this case, along $g_1 = g_2$), there are signatures of a nonlinear departure between the two models at a sufficient distance from the fixed point. We additionally consider an asymmetric set of parameter values which place the fixed point away from $g_1 = g_2$. Here we see stark differences in the global phase portrait; the most clear example of this is a rotation of the fast eigenspace by nearly ninety degrees. In this way the trajectories with and without the metric are almost orthogonal.

\bibliography{apssamp.bib}